\documentclass[reprint,aps,pra,notitlepage,amsmath,amssymb,nofootinbib,longbibliography,floatfix,superscriptaddress, preprintnumbers,twocolumn]{revtex4}

\usepackage[utf8]{inputenc}
\usepackage{amssymb,amsmath,amsfonts,amsthm,epsfig,epstopdf,array,mathrsfs}
\usepackage{float}
\usepackage{bm}
\usepackage{graphicx,nicefrac}  
\usepackage{tikz}
\usepackage{physics}
\usepackage{subfigure}
\usepackage{siunitx}
\usepackage{comment}
\usepackage{mathtools}
\usepackage{dsfont}

\usepackage{lipsum}

\usepackage{wrapfig}
\usepackage{enumitem}
\usepackage[colorlinks=true,linkcolor=blue,citecolor=magenta,urlcolor=magenta,plainpages=false,pdfpagelabels]{hyperref}
\usepackage{bm}
\usepackage[most]{tcolorbox}
\usepackage[normalem]{ulem}

\usepackage{multirow}
\makeatletter 
    
\renewcommand\onecolumngrid{
\do@columngrid{one}{\@ne}%
\def\set@footnotewidth{\onecolumngrid}
\def\footnoterule{\kern-6pt\hrule width 1.5in\kern6pt}%
}

\renewcommand\twocolumngrid{
        \def\footnoterule{
        \dimen@\skip\footins\divide\dimen@\thr@@
        \kern-\dimen@\hrule width.5in\kern\dimen@}
        \do@columngrid{mlt}{\tw@}
}%

\makeatother    

\definecolor{coolblack}{rgb}{0.0, 0.18, 0.39}
\definecolor{darkred}{rgb}{0.5,0,0}
\definecolor{darkgreen}{rgb}{0,0.5,0}
\definecolor{darkblue}{rgb}{0,0,0.5}
\definecolor{lapislazuli}{rgb}{0.15, 0.38, 0.61}
\definecolor{venetianred}{rgb}{0.78, 0.03, 0.08}
\definecolor{bleudefrance}{rgb}{0.19, 0.55, 0.91}
\definecolor{dogwoodrose}{rgb}{0.84, 0.09, 0.41}

\definecolor{or}{rgb}{0.96, 0.53, 0.12}
\definecolor{bl}{rgb}{0,0.412,0.85}

\newcommand{\mathcheck}[1]{\color{dogwoodrose}{#1}}
\newcommand{\tcp}[1]{\mathcheck{\tilde{c}_\tp}}

\newcommand{\ci}{\mathrm{i}}
\newcommand{\ee}{\mathrm{e}}

\newcommand{\tv}{\mathrm{v}}

\newcommand{\tk}{\mathrm{k}}

\newcommand{\cs}{c_\mathrm{s}}

\newcommand{\vx}{\bs{\mathrm{x}}}

\newcommand{\vk}{\bs{\mathrm{k}}}

\newcommand{\vtv}{\bs{\tv}}

\newcommand{\dif}{\mathrm{d}}
\newcommand{\vna}{\bs{\nabla}}

\newcommand{\lr}[1]{\left(#1\right)}

\newcommand{\bs}[1]{\boldsymbol{#1}}

\graphicspath{{./figures/}} 

\begin{document}

\title{Listen to the vacuum: quantum fluids as laboratories for quantum field entanglement}

\author{Adri\`a Delhom}
\email{adria.delhom@lkb.upmc.fr}
\affiliation{Laboratoire Kastler Brossel, Sorbonne Université, CNRS, ENS-Université PSL, Collège de France, 4 Place Jussieu, 75005 Paris, France}
\author{Álvaro Parra-López}
\email{alvarop@uio.no}
\thanks{These authors have contributed equally to this work.}
\affiliation{Department of Physics, University of Oslo, N-0316 Oslo, Norway}
\author{Patricia Ribes-Metidieri}
\email{patricia.ribesmetidieri@york.ac.uk}
\thanks{These authors have contributed equally to this work.}
\affiliation{Department of Mathematics, University of York, Heslington, York YO10 5DD, UK}
\author{Ivan Agullo}
\email{agullo@valer-f.es}
\affiliation{Instituto de Física Corpuscular (IFIC), CSIC-Universitat de València and Departament de Física Teòrica, Spain}
\affiliation{ValER, Valencian Foundation for Excellence in Research, 12001
Castelló de la Plana, Spain}

\begin{abstract}
Quantum field theory predicts that any two disjoint spatial regions are entangled in the vacuum, regardless of their separation. This structure has not been tested experimentally. We propose a protocol to measure entanglement between local field modes in atomic Bose--Einstein condensates (BECs) and quantum fluids of light, whose long-wavelength acoustic excitations realize a quantum field. The protocol combines existing Gaussian tomography techniques that reconstruct the state of this acoustic field with recent theoretical results on which localized modes are entangled. We assess it on the platforms used in three recent experiments, accounting for thermal noise and finite measurement precision. In the one- and two-dimensional atomic BECs, we find that temperature---rather than measurement precision---is the limiting factor. Subsystems made of many localized modes remain entangled up to $5.4$ and $6.8$~nK, respectively, and, using a Gaussian error model, we find that their entanglement can be detected at three standard deviations up to $4.8$ and $5.6$~nK, a factor of two to three below the operating temperatures. Both threshold temperatures are of the order of $\hbar\cs/k_B R$, with $R$ the size of the modes and $\cs$ the speed of sound, so smaller modes raise the signal. In one dimension, an imaging resolution of about $1\,\mu$m would bring the detection threshold to $12$~nK, close to the $14$~nK at which the experiment operates. In a driven-dissipative polariton fluid, whose steady state is not thermal, the requirement is on precision instead. Neglecting the excitonic reservoir and the lattice phonons, and within the same error model, entanglement can be detected at three standard deviations for relative errors in the reconstructed second moments below $13\%$. Our analysis thus provides a quantitative roadmap toward the first direct observation of vacuum entanglement in quantum field simulators.
\end{abstract}

\maketitle

\section{Introduction}
\label{sec:intro}

Quantum Field Theory (QFT) makes precise and quantitative predictions about how entanglement is distributed among localized field degrees of freedom in the vacuum~\cite{Botero:2003wov,PhysRevD.78.044023,PhysRevD.80.124031,Nambu:2013rta,Hotta:2015yla,Hollands:2017dov,Bianchi:2019pvv,PhysRevD.108.045002,Ruep:2021fjh,Martin_2022,Klco:2021cxq,Trevison_2019,Martin:2021xml, NatalieUVIR,Natalie1,Espinosa_Portal_s_2022,Agullo:2023fnp,Natalie3,Agullo:2024har,Pye:2026siw,Pye:2026ehc}. Yet this entanglement structure has so far remained experimentally untested. This gap is striking, since entanglement is not only a defining feature of quantum systems~\cite{Schrodinger:2008pyl,Einstein:1935rr} but also a resource that can nowadays be generated, manipulated, and certified in non-relativistic systems with remarkable control~\cite{Aspect:1982fx,Horodecki:2009zz}. It underpins quantum computation, sensing, simulation and communication~\cite{Nielsen:2012yss,Degen:2016pxo,Georgescu:2013oza,Gisin:2007hui}, and lies at the heart of the ongoing quantum technology revolution~\cite{Acin:2017gyd}. Its reach, however, has been argued to extend beyond technological applications: entanglement provides a unique tool to probe the structure of our most fundamental theories, including QFT~\cite{Witten:2018zxz,Hollands:2017dov,Calabrese:2004eu} and the Standard Model~\cite{Beane:2018oxh,Afik:2020onf,Afik:2022kwm,Afik:2022dgh,ATLAS:2023fsd}, and has become a central ingredient in modern approaches to the nature of spacetime itself~\cite{Jacobson:1995ab,Ryu:2006bv,VanRaamsdonk:2010pw,Swingle:2018ekw,Bianchi_2023}.

The ability of quantum fields to redistribute entanglement not only turns their correlations into a valuable resource for quantum communication~\cite{Reznik:2000mm,Reznik:2003mnx,Pozas-Kerstjens:2015gta}, but also opens a window onto the interplay between quantum mechanics and causality. Identifying this window was foundational for the field of Relativistic Quantum Information, which has since developed a rich research program around it~\cite{Peres:2002wx,Ralph:2012mdp}. More recent works illuminate this quantum-causality interplay by characterizing the entanglement between localized, spatially separated modes of the field \cite{Trevison_2019,NatalieUVIR,Martin:2021xml,Espinosa_Portal_s_2022,Natalie1,Natalie3,Agullo:2023fnp,Agullo:2024cln,Agullo:2024har,Agullo:2025dxp,Agullo:2025lug,Pye:2026siw,Pye:2026ehc}.

The picture that emerges is nuanced. Any two regions are entangled~\cite{Reeh:1961ujh,Witten:2018zxz,Hollands:2017dov,Ruep:2021fjh}, but they host (mathematically) infinitely many degrees of freedom. However, a generic pair of compactly supported modes is typically not entangled, indicating that entanglement distributes in a subtle way \cite{Agullo:2023fnp}. Additionally, the entanglement decays with the separation, is suppressed by the field mass and the number of spatial dimensions, and is degraded by temperature. The distribution of entanglement in multimode Gaussian states has been characterized using partner systems and negativity cores \cite{Botero:2003wov,Natalie1,Natalie3,Hotta:2015yla,Trevison_2019,Hackl:2019hfl,Agullo:2024har,Agullo:2025dxp,Agullo:2025lug,Pye:2026siw,Pye:2026ehc}.  These tools turn an existence statement---the vacuum is entangled across any two regions---into an operational prescription: which observables to measure. The strength of our proposal is that we combine a tomographic protocol on Gaussian states with the knowledge of which modes to look at.

A direct test of entanglement between localized field modes would open an empirical window to a class of properties of QFT that has so far rested on theory alone. Some first steps in this direction have already been taken. Tomographic reconstructions in one-dimensional condensates~\cite{Gluza:2019rgx} have verified the area law of mutual information~\cite{Tajik:2022ycs} (see also \cite{Jarema:2025yfo,Jarema:2025aip}), a quantity that does not separate entanglement from classical correlations. Proposals to test entanglement harvesting~\cite{Reznik:2000mm,Pozas-Kerstjens:2015gta,Lindel:2023rfi,Gooding_2024,Teixido-Bonfill:2025wqb,Perche:2025buo} follow a different route: localized probes are coupled to the field; the interaction allows part of the field entanglement to be swapped to the probes, and the aim is to measure the entanglement they acquire. Since the probes do not interact directly, any entanglement between them is a smoking gun of field entanglement. In this article, we explore a different and complementary route to testing field entanglement (see \cite{Agullo:2024lry} for previous work in this direction). This route does not use intermediary probes; instead, it targets the field directly and tests its entanglement, in line with the strategy followed in a recent measurement of mutual information~\cite{Tajik:2022ycs}. 

Our approach rests on two ingredients that have so far existed only separately: a tomographic reconstruction of localized field modes, demonstrated in cold-atom systems~\cite{Gluza:2019rgx,Tajik:2022ycs} and available in quantum fluids of light via homodyne detection~\cite{Karr2004SqueezingPolaritons,Bramati2007CorrelatedPolaritons,Boulier:2014us,2020FreqResolvedHomodyne,2021BalancedHomodinePolaritons,2023TimeResolvedHomodyne,Brune:2025wz}; and the knowledge of which modes to reconstruct, provided by the recent developments of the local-mode program~\cite{Agullo:2023fnp,Trevison_2019,Agullo:2024har,Agullo:2025dxp}.

We aim to help bridge theory and experiment by showing how quantum-fluid platforms can combine these two ingredients to close the gap. Inhomogeneous or time-dependent fluid configurations have been used in analogue gravity to simulate quantum fields on curved geometries~\cite{Eckel:2017uqx,Viermann2022Nature,Sparn2024PRL,Nguyen:2015ilv,Jacquet:2021scv} and to observe the correlations generated in field-theoretic particle-creation processes~\cite{Jaskula:2012ab,Hung:2012nc,Steinhauer:2015saa,MunozdeNova:2018fxv}. We focus on stationary, homogeneous fluids, whose long-wavelength quantum fluctuations are described by a scalar quantum field in flat spacetime; the analysis can be extended to curved effective geometries. Our main goal is to quantify the observability window of the protocol. The main source of uncertainty in our analysis lies in the modeling of noise and experimental errors, which vary strongly from one experiment to another. Our tools can be adapted to any given noise model; for concreteness, in our numerical analysis we have adopted a one-parameter Gaussian model of the measurement uncertainties and used Monte Carlo methods to propagate them to the derived quantities.

Our main results, detailed in Sec.~\ref{sec:results} and collected in Table~\ref{tab:summary}, are the following. 
1) \emph{Subsystems made of several modes enhance the signal.} A single pair of localized modes loses its entanglement at rather low temperatures, between $1$ and $2$~nK. Grouping contiguous modes into two alternating subsystems raises this temperature with the number of modes: to $6.8$~nK for the nine that fit in the two-dimensional condensate of Refs.~\cite{Viermann2022Nature,Sparn2024PRL}, and to $5.4$~nK for the sixteen that fit in the one-dimensional (quasi)condensate of Ref.~\cite{Tajik:2022ycs}. 
2) \emph{In condensates, temperature rather than precision is the limiting factor.} These experiments operate at $10.2$ and $14$~nK, above the temperatures at which the entanglement of these configurations vanishes. Assuming a Gaussian error model with relative uncertainties of $10\%$ on the reconstructed second moments, this entanglement can be detected at three standard deviations ($3\sigma$) up to $5.6$ and $4.8$~nK, respectively---between a third and a half of their operating temperatures. {These detection thresholds depend on the error model, and a precise value depends on the details of each experiment.} 
3) \emph{We identify what would close this gap.} Colder gases, more modes and mode shapes optimized for each platform all reduce it. So do smaller modes: for configurations with many modes, the entanglement vanishes at a temperature of the order of $T_R=\hbar\cs/k_BR$, with $R$ the size of the modes; this quantity gives a simple, order-of-magnitude criterion to screen other platforms (Sec.~\ref{sec:screening}). In one dimension, where the reconstruction has already been demonstrated~\cite{Gluza:2019rgx}, an imaging resolution of about $1\,\mu$m would raise the $3\sigma$ detection threshold to $12$~nK, close to the operating one, and could be further raised via mode-shape optimization. 
4) \emph{In quantum fluids of light the requirement is on the reconstruction of the acoustic field, not on the state}. The steady state of their fluctuations is not a thermal state~\cite{Busch:2013gna}. Localized modes are entangled in it only if their support is  below the size at which the excitations behave as a relativistic field, and their entanglement can be detected in the platform reported in~\cite{Claude2023} if the second moments of the intracavity acoustic field are reconstructed with relative errors below 13\%---provided that the excitonic reservoir~\cite{Stepanov_2019_reservoir} and the phonons of the semiconductor lattice~\cite{frerot2024phonons} do not significantly modify our results. Homodyne detection can reconstruct second moments of optical fields with statistical errors below one percent of the vacuum variance~\cite{DAuria2009}, and the symplectic eigenvalue that witnesses their entanglement with even smaller ones~\cite{Zhu2026}. The second moments of the acoustic field follow from those of the emitted light through input--output relations (Sec.~\ref{sec:polaritonprotocol}), that add uncertainty to the reconstruction.

This article is organized as follows. Section~\ref{sec:VacEntLocalModes} introduces vacuum entanglement between localized modes: a pedagogical route from two oscillators to a quantum field (Sec.~\ref{sec:pedagogical}), the finite-mode framework, Gaussian states and the logarithmic negativity (Sec.~\ref{sec:GaussianLN}), and what is known about where the entanglement is (Sec.~\ref{sec:ModeChoice}). Section~\ref{sec:QFTinFluids} reviews how homogeneous quantum fluids realize a scalar field in Minkowski spacetime, and Sec.~\ref{sec:MeasurementAndDetectability} presents the protocol and its implementation in atomic BECs and in polariton fluids. Section~\ref{sec:results} contains the results: the family of localized modes {and the temperature scale set by their size} (Sec.~\ref{sec:modes}); the critical and detection temperatures and how to read the results (Sec.~\ref{sec:merit}); the entanglement and its detectability in two-dimensional condensates (Sec.~\ref{sec:BEC2D}), in one-dimensional (quasi)condensates (Sec.~\ref{sec:BEC1D}) and in polariton fluids (Sec.~\ref{sec:polaritons_results}), collected in Table~\ref{tab:summary}; their robustness against our assumptions (Sec.~\ref{sec:robust}); {and a screening criterion for experiments based on that scale (Sec.~\ref{sec:screening})}. Section~\ref{sec:outlook} summarizes the results and discusses what a first detection requires in each platform, the limitations of our estimates and the extensions of this work. Appendix~\ref{subsubsec:detectability_frontier} describes the statistical model that yields the detectability frontier for each platform, Appendix~\ref{app:IRcutoff} the dependence on the infrared cutoff and on the acoustic approximation, and Appendix~\ref{app:cycle} the reconstruction from density and dynamics, with the details of the required contraction--expansion cycle and its effects on the entanglement between localized modes.

Throughout the paper we set $\hbar=k_B=1$ in formal expressions and restore them when quoting values for specific platforms. In the field-theoretic sections we also set the speed of light $c = 1$; for the acoustic field this role is played by the speed of sound $\cs$ (Sec.~\ref{sec:QFTinFluids}). $D$ denotes the number of spatial dimensions, and we adopt the convention $\tilde{h}(\vk) = \int \dif^D x \, h(\vx)\, \ee^{\ci \vk \cdot \vx}$ for the Fourier transform.

\section{Vacuum entanglement between localized modes}
\label{sec:VacEntLocalModes}

\subsection{From two oscillators to a quantum field}
\label{sec:pedagogical}

Vacuum entanglement is often perceived as unintuitive. To reach a broad audience, we begin by building intuition using a simple system with all the relevant ingredients: two coupled quantum harmonic oscillators in their ground state. We then extend the discussion to an infinite lattice of coupled oscillators and finish by introducing vacuum entanglement between local degrees of freedom of a free quantum field. Readers who are familiar with QFT vacuum entanglement can skip to  Sec.~\ref{sec:GaussianLN}.

\begin{figure}[h]
    \centering
    \begin{tikzpicture}
        \node (q) at (current page.center) {\includegraphics[width=0.4\textwidth]{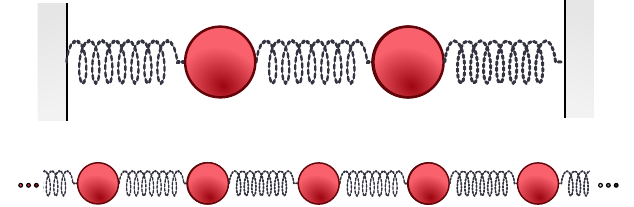}}; 
        \node[anchor=north] at ([xshift=-0.05cm]q.north) {$k$}; 
        \node[anchor=north] at ([xshift=-1.1cm]q.north) {\textcolor{red}{$m$}}; 
        \node[anchor=north] at ([xshift=1.05cm]q.north) {\textcolor{red}{$m$}};
        \node[anchor=north] at ([xshift=-1.05cm,yshift=-1.25cm]q.north) {$\phi_1$}; 
        \node[anchor=north,yshift=-1.25cm] at ([xshift=1.05cm]q.north) {$\phi_2$};
        \node[anchor=north] at ([xshift=-2.2cm]q.north) {$k$}; 
        \node[anchor=north] at ([xshift=2cm]q.north) {$k$}; 
        
    \end{tikzpicture}
    \caption{Top: two coupled harmonic oscillators. Bottom: a schematic representation of a homogeneous lattice field theory.}
    \label{fig:CoupledOscilators}
\end{figure}

\emph{Two coupled {quantum harmonic} oscillators.} Consider two particles of mass $m$ coupled by three springs of constant $k$, as in the top panel of Fig.~\ref{fig:CoupledOscilators}. In terms of the canonical position and momentum operators $(\hat \phi_1,\hat \pi_1)$ and $(\hat \phi_2,\hat \pi_2)$, the Hamiltonian is
\begin{equation}
    \hat{H}=\frac{\hat{\pi}_1^2+\hat{\pi}_2^2}{2m}+\frac{k}{2}\Big[\hat{\phi}_1^2+\hat{\phi}_2^2+(\hat{\phi}_2-\hat{\phi}_1)^2\Big].
    \label{eq:TwoOscillatorsH}
\end{equation}
The dynamics decouples in the normal modes
\begin{equation}
    \hat{\Phi}_\pm=\frac{\hat{\phi}_1\pm\hat{\phi}_2}{\sqrt{2}},\qquad \hat{\Pi}_\pm=\frac{\hat{\pi}_1\pm\hat{\pi}_2}{\sqrt{2}},
\end{equation}
for which {the Hamiltonian} in Eq.~\eqref{eq:TwoOscillatorsH} becomes the sum of two independent oscillators,
\begin{equation}
\hat{H}=\frac{\hat{\Pi}_+^2}{2m}+\frac{m \omega_+^2}{2}\hat{\Phi}_+^2+\frac{\hat{\Pi}_-^2}{2m}+\frac{m \omega_-^2}{2}\hat{\Phi}_-^2,
\label{eq:TMSV}
\end{equation}
with {frequencies} $\omega_+=\sqrt{k/m}$ and $\omega_-=\sqrt{3k/m}$. The ground state---or vacuum---is therefore the product of the ground states of the normal modes, $|0\rangle=|0\rangle_+\otimes|0\rangle_-$.  It contains no entanglement between them. 

The same state, however, is entangled when written in terms of states for each local oscillator. A straightforward calculation shows that the reduced state of each oscillator is mixed, with entanglement entropy $S\simeq 0.136$ bits. This example illustrates two general features. First, two coupled degrees of freedom are generically entangled in the ground state of the system---the coupling is the origin of the entanglement. Second, entanglement is not a property of quantum states alone, but also of a choice of partition of the system: in the previous example, two different factorizations of the Hilbert space---one associated with the normal modes, $\mathcal{H}=\mathcal{H}_+\otimes \mathcal{H}_-$, and another associated with the  individual oscillators  $\mathcal{H}=\mathcal{H}_1\otimes \mathcal{H}_2$---lead to different entanglement.

\emph{A chain of coupled harmonic oscillators.} We next consider an infinite chain of coupled quantum harmonic oscillators, as illustrated in the bottom panel of Fig.~\ref{fig:CoupledOscilators}. Each site $i\in\mathbb{Z}$, at position $\phi_i=i\epsilon$ with $\epsilon$ the lattice spacing, is described by a canonical pair $(\hat\phi_i,\hat\pi_i)$, with $[\hat\phi_i,\hat\pi_j]=\ci\,\delta_{ij}$, and the Hamiltonian is
\begin{equation}
    {\hat{H}}=\frac{1}{2}\sum_{i=-\infty}^{\infty}\left[\hat{\pi}_i^2+\left(\frac{\hat{\phi}_{i+1}-\hat{\phi}_{i}}{\epsilon}\right)^2+m^2 \hat{\phi}_i^2\right].
    \label{eq:LatticeH}
\end{equation}
The nearest-neighbor coupling is written in a form that explicitly becomes the gradient term in the continuum limit. The normal modes are the canonical pairs weighted by lattice plane waves, $\hat\phi_{\rm k}\propto\sum_j e^{-i{\rm k}x_j}\hat\phi_j$ and $\hat\pi_{\rm k}\propto\sum_j e^{-i{\rm k}x_j}\hat\pi_j$ with ${\rm k}\in(-\pi/\epsilon,\pi/\epsilon]$  (more precisely, by their real and imaginary parts, so that the operators are Hermitian). In terms of these modes, Eq.~\eqref{eq:LatticeH} is again a sum of independent oscillators, of frequencies $\omega_\tk^2=m^2+(4/\epsilon^2)\sin^2(\tk\epsilon/2)$. As before, the vacuum is the product of the normal-mode vacua, and normal modes are not entangled. 

However, each normal mode is delocalized across the entire chain. Such modes cannot be accessed by experiments confined to a finite spatial subregion, which naturally probe local degrees of freedom. The simplest of these local modes are characterized by the canonical operators describing the oscillators themselves; more generally, a local degree of freedom is described by any canonical pair
\begin{equation}
     \hat{\phi}_f=\sum_i f_i \hat{\phi}_i,\qquad \hat{\pi}_g=\sum_i g_i \hat{\pi}_i,
    \label{eq:LatticeLocalMode}
\end{equation}
where $f_i$ and $g_i$ vanish outside a finite set of sites, and satisfy $\sum_i f_i g_i=1$, so that $[\hat\phi_f,\hat\pi_g]=\ci$. In the vacuum, it is straightforward to check that the reduced state of any such local degree of freedom is always mixed. Since the global state is pure, every local degree of freedom is entangled with the rest of the chain.

As in the example with two oscillators, this is not surprising once one realizes that any local degree of freedom is coupled to the rest of the system; the coupling is responsible for the entanglement in the vacuum.

\emph{A quantum field.} {In the continuum limit, the lattice variables are replaced by a scalar field} $\hat\phi(\vx)$ and {its conjugate momentum} $\hat\pi(\vx)$, {satisfying the equal-time canonical commutation relations} $[\hat\phi(\vx),\hat\pi(\vx')]=\ci\,\delta^D(\vx-\vx')$ on a spatial slice $\Sigma$ of Minkowski spacetime with $D$ spatial dimensions,\footnote{The construction {can be extended} to any globally hyperbolic spacetime.} with Hamiltonian
\begin{equation}
    {\hat{{H}}}=\int_\Sigma \dif^D\vx\frac{1}{2}\left(\hat{\pi}^2+|\vna\hat{\phi}|^2+m^2 \hat{\phi}^2\right).
    \label{eq:FieldH}
\end{equation}
Normal modes are plane waves in terms of which the field can be expanded as
\begin{equation}
    \hat{\phi}(t,\vx)=\int \frac{\dif^{D}\vk}{(2\pi)^{D/2}}\frac{1}{\sqrt{2\omega_\tk}}\lr{\hat{a}_{\vk}\ee^{\ci(\vk\cdot\vx-\omega_{\tk} t)}+\mathrm{h.c.}},
\label{eq:FieldExpansion}
\end{equation}
where the corresponding annihilation operators $\hat a_{\vk}$ define the Minkowski vacuum through $\hat a_{\vk}|0\rangle=0$ for all $\vk$. Here, $\omega_\tk=\sqrt{|\vk|^2+m^2}$ and $[\hat a_{\vk},\hat a^\dagger_{\vk'}]=\delta^D(\vk-\vk')$ satisfy Dirac-delta normalization. Notice that plane-wave normal modes do not describe  normalizable states of the theory. Rather, normalizable one-particle states are more precisely described by wave packets. The latter are superpositions of plane waves with a smooth momentum profile, and the same is true of the local modes below---they are superpositions of normal modes weighted by the Fourier transform of the smearing function. Normal modes are not entangled in the Minkowski vacuum. 

\begin{figure}[h]
    \centering
    \begin{tikzpicture}
        \draw[thick,black] (-2,1) -- (2,1) -- (4,-1) -- (-4,-1) -- cycle; 
        \node[anchor=south] at (0,-0.75) {\includegraphics[width=2cm]{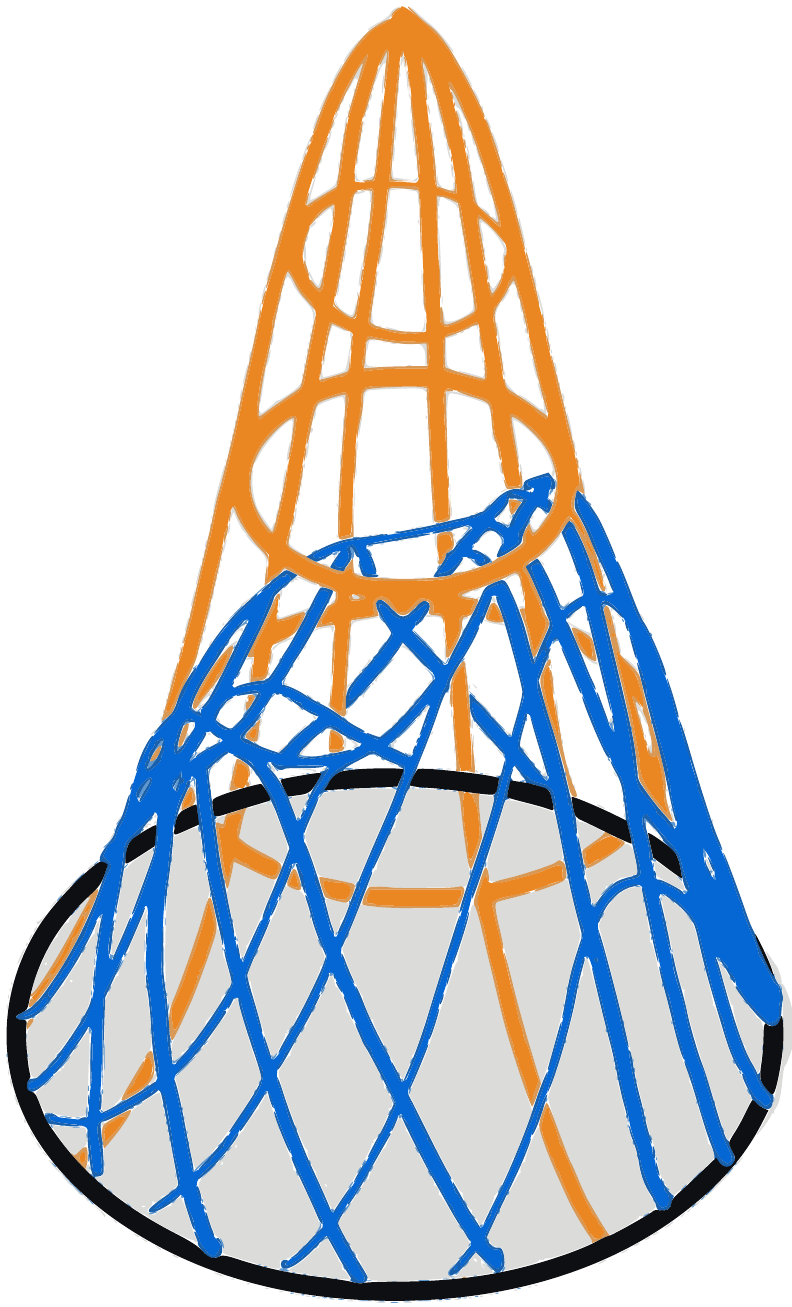}};
        \node[anchor=south east] at (3.5,-1) {$\Sigma$}; 
        \node at (-0.5, 2) {\color{or} $f$};
         \node at (1, 0.5) {\color{bl} $g$};
         \node[anchor=north] at (0,-1) {$\int_\Sigma \mathrm{d}V {\color{or}f} {\color{bl}g} = 1$}; 
    \end{tikzpicture}
    \caption{ Local degree of freedom of the quantum field defined by smearing field and momentum operators with overlapping functions of compact support.}
    \label{fig:LocalModes}
\end{figure}

Local modes are defined in analogy to the discrete case, by smearing the field operator and its conjugate momentum with \textit{localized} functions\footnote{Technically, functions of compact support, which vanish outside a finite spatial region in $\Sigma$.}
\begin{equation}
     \hat{\phi}_f=\int_\Sigma \dif^D \vx\, f \hat{\phi},\qquad \hat{\pi}_g=\int_\Sigma \dif^D\vx\, g \hat{\pi},
\label{eq:SmearedOperators}
\end{equation}
with $\int_\Sigma \dif V_\Sigma\, fg=1$ so that $[\hat{\phi}_f,\hat{\pi}_g]=\ci$ (see Fig.~\ref{fig:LocalModes}). 

There is one genuinely new feature with respect to the lattice: the analogous canonical operators describing lattice sites, the field and its momentum at a point, are ill defined as operators. Operationally, isolating them would require infinite spatial resolution; mathematically, $\hat\phi(\vx)$ and $\hat\pi(\vx)$ are operator-valued distributions with divergent fluctuations, and only their smeared versions in Eq.~\eqref{eq:SmearedOperators} are well-defined operators on the Hilbert space of the theory. Smeared operators are thus not merely a convenient choice: they are the only localized degrees of freedom that can be defined in a continuum QFT. As in the discrete cases, the reduced state of any localized mode in the Minkowski vacuum is mixed~\cite{Hollands:2017dov}. Therefore, every local degree of freedom is entangled with the rest of the field. 

Two remarks will be useful later. First, although wavepackets with finite momentum width are not strictly compactly supported---due to their spatial tails---they can nevertheless define effectively localized physical modes, and in some platforms detection is usually described in such modes (Sec.~\ref{sec:MeasurementAndDetectability}). Second, we focus on spatially localized degrees of freedom as they naturally allow us to test how entanglement is distributed in space. What any experiment accesses is a finite set of modes, whether these are defined in position or in momentum space, and both pictures can be translated into each other via standard Fourier transforms of the smearing functions: inserting Eq.~\eqref{eq:FieldExpansion} in Eq.~\eqref{eq:SmearedOperators} at $t=0$ gives
\begin{align}
    \hat\phi_f&=\int\frac{\dif^D\vk}{(2\pi)^{D/2}}\frac{1}{\sqrt{2\omega_\tk}}\Big(\tilde f(\vk)\,\hat a_{\vk}+\tilde f^*(\vk)\,\hat a^\dagger_{\vk}\Big),\nonumber\\
    \hat\pi_g&=-\ci\int\frac{\dif^D\vk}{(2\pi)^{D/2}}\sqrt{\frac{\omega_\tk}{2}}\Big(\tilde g(\vk)\,\hat a_{\vk}-\tilde g^*(\vk)\,\hat a^\dagger_{\vk}\Big).
    \label{eq:SmearedModesFourier}
\end{align}
The correlation functions of these modes can therefore be expressed as an integral over momenta weighted by the Fourier transforms of the smearing functions. This is the representation we use to compute the entanglement measures considered in this paper.
\subsection{Accessible subsystems, Gaussian states and logarithmic negativity}
\label{sec:GaussianLN}

That the vacuum is entangled across localized degrees of freedom is not a peculiarity of the examples above but a structural property of QFT, established by a number of rigorous results. The central one is the Reeh--Schlieder theorem~\cite{Reeh:1961ujh,Haag:1992hx,Witten:2018zxz}, which states that the vacuum is cyclic and separating for the algebra of observables associated with any open region of spacetime with nontrivial causal complement. Operationally, acting on the vacuum with operators localized in an arbitrarily small region suffices to approximate any state of the theory arbitrarily well, which reflects the fact that the vacuum does not factorize with respect to localized degrees of freedom~\cite{Witten:2018zxz}. This non-factorization has sharp physical consequences: it underlies the maximal violation of Bell inequalities by the vacuum between complementary wedges~\cite{Summers:1985pzz,Summers:1987fn}, and it has been used to show that the local algebras associated with spacelike-separated bounded regions are entangled in every state of the theory with bounded energy~\cite{Hollands:2017dov}.

These results, however, refer to \emph{local algebras}: the algebras generated by all field observables supported in a region, including those probing arbitrarily short distances. Such algebras are Type III von Neumann factors, and their entanglement structure includes contributions from arbitrarily short-distance degrees of freedom. This is reflected, for instance, in the divergence of the entanglement entropy associated with spatial regions~\cite{Bombelli:1986rw,Srednicki:1993im,Calabrese:2004eu}. An experiment never accesses a local algebra: it accesses a finite number of coarse-grained observables, with finite spatial resolution. The challenge we address is to identify the portion of the entanglement structure of the field that is operationally accessible under realistic conditions, paving the way for current and future experiments to establish its existence and progress toward its operational control.

For this reason, we describe experimentally accessible subsystems by finitely generated subalgebras of localized field modes~\cite{Agullo:2023fnp,Hackl:2019hfl,Klco:2020rga}. An $N$-mode subsystem is generated by the vector of canonical operators
\begin{equation}
    \bm{\hat \xi} = (\hat \phi_{f_1},\hat \pi_{g_1}, \dots , \hat \phi_{f_N},\hat \pi_{g_N})^\top,
    \label{eq:PhaseSpaceVector}
\end{equation}
with smearing functions $\{f_i\}_{i=1}^N$ and $\{g_i\}_{i=1}^N$ normalized such that their commutation relations can be written in terms of the $2N$-dimensional symplectic form
\begin{equation}
[\hat\xi^{i}, \hat \xi^j ] = \ci \Omega^{ij},
    \label{eq:CCR}
\end{equation}
with
\begin{equation}
\bm \Omega = \bigoplus_{I=1}^N \bm \Omega_2, \qquad     \bm \Omega_2 = \left(\begin{matrix}
        0 & 1 \\ 
        -1 & 0
    \end{matrix}\right).
    \label{eq:SymplecticForm}
\end{equation}
The subalgebra of observables generated by {the smeared operators in Eq.~}\eqref{eq:PhaseSpaceVector} is a Type I factor, for which the standard tools of quantum information theory apply. At the same time, it retains the relevant physics of the full theory: as a consequence of the Reeh--Schlieder theorem, restricting the vacuum to such a localized factor necessarily results in a mixed state~\cite{Hollands:2017dov}.

\begin{figure*}[t]
    \centering
    \includegraphics[width=\textwidth]{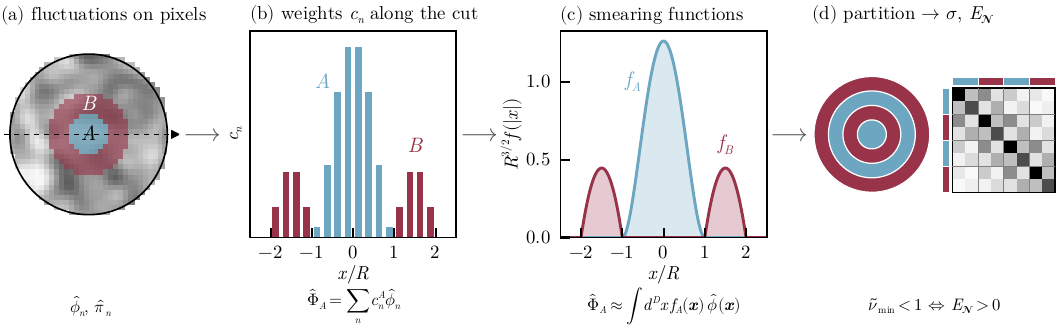}
    \caption{From pixels to localized modes. (a) Tomography yields the field and momentum fluctuations on the pixels of the detection scheme; tinted: the pixels of a ball mode ($A$) and a surrounding shell mode ($B$); dashed: the cut shown in (b) and (c); repeated preparations give their covariance. Since we restrict to Gaussian states this is enough to reconstruct the state of the field. (b) Localized observables are built as weighted sums of the pixels; the weights are the smearing functions evaluated on the pixel grid, shown here along the cut (pixel size $R/4$). (c)  Profiles along the cut of the smearing functions of Eqs.~\eqref{eq:f_ball}--\eqref{eq:f_shell}  plotted as $R^{3/2}f$, which does not depend on $R$, for  $\delta=2$, $n=1$; the conjugate momenta use $g=Rf$. (d) Grouping a ball and $N_S$ shells into two alternating subsystems gives a $2(N_S+1)$-dimensional covariance matrix $\bm\sigma$, from which the logarithmic negativity between $A$ and $B$ follows by partial transposition.}
    \label{fig:schematic_smeared_operators}
\end{figure*}

Which observables are chosen depends on the measurement protocol, and therefore on the platform. The concrete construction we have in mind is illustrated in Fig.~\ref{fig:schematic_smeared_operators}, and is the following: quantum state tomography with finite spatial resolution yields the correlation functions of the field on a discrete set of spatial pixels (Sec.~\ref{sec:MeasurementAndDetectability}). Localized observables are then built as weighted sums of the reconstructed pixels; when the pixel size is small compared to the scale over which the weights vary, these sums are discrete approximations of the smeared operators {in Eq.~}\eqref{eq:SmearedOperators}, with smearing functions given by the weights. The weighting can be applied a posteriori, in the post-processing of the data, so the choice of weights is entirely in the hands of the experimentalist and it is the central design freedom of the protocol: as we discuss in Sec.~\ref{sec:ModeChoice}, it makes the difference between measuring a large amount of entanglement and measuring none. 

\emph{Gaussian states.} Throughout this work we restrict attention to Gaussian states. These states are routinely prepared and accessed in the laboratory, and they greatly simplify the quantification of entanglement from the theoretical point of view. Gaussian states include the vacuum and thermal states of free fields, relevant to this work, as well as any state produced from them by linear processes.

A Gaussian state is completely characterized by the first moments, $\mu^i = \langle\hat \xi^i\rangle$, which vanish for all states considered in this work, including vacuum and thermal states, and by the covariance matrix
\begin{equation}
    \bm \sigma = \langle\{\bm{\hat{\bar \xi}},\bm{\hat{\bar \xi}}^\top\}\rangle,\qquad \hat{\bar \xi}^i = \hat \xi^i - \mu^i \mathbb{I},
    \label{eq:CovarianceMatrix}
\end{equation}
where $\{A,B\} = AB + BA$ denotes the anticommutator---the antisymmetric part of the second moments is fixed by the commutation relations and carries no information about the state. Since we restrict to Gaussian states, higher-order moments can be obtained from first and second order moments via Wick's theorem---in the experiments, the Gaussianity assumption can be certified by checking that higher-order moments can indeed be reconstructed from the measured first and second moments~\cite{Tajik:2022ycs}. With this normalization, the vacuum of a single oscillator has $\bm\sigma=\mathbb{I}_2$, and the uncertainty principle reads $\bm\sigma+\ci\bm\Omega\geq 0$. The basis-independent content of $\bm\sigma$ is encoded in its symplectic eigenvalues, $\{\nu_1,\dots,\nu_N\}=|\mathrm{spec}(\ci\bm\Omega\bm\sigma)|$, which satisfy $\nu_I\geq 1$ due to the uncertainty principle, with equality for all $I$ if and only if the state is pure. Purity, von Neumann entropy and mutual information across a bipartition are all functions of the symplectic eigenvalues~\cite{Serafini2017}.

For a free field, a thermal state at temperature $T$ is a Gaussian state with zero mean. For the modes {in Eq.~}\eqref{eq:PhaseSpaceVector}, the covariance matrix follows directly from {Eq.~}\eqref{eq:SmearedModesFourier}
\begin{widetext}
\begin{align}
    \langle\{\hat \phi_{f_I}, \hat{\phi}_{f_J}\}\rangle_{\beta} &= \int \frac{\dif^D\vk}{(2\pi)^D} \frac{1}{\omega_\tk}\, \mathrm{Re}\big[\tilde{f}_I(\vk)\tilde{f}_J^*(\vk)\big]\, \big(1 + 2 n_{T}(\omega_\tk)\big),\nonumber\\
    \langle\{\hat \pi_{g_I}, \hat{\pi}_{g_J}\}\rangle_{\beta} &= \int \frac{\dif^D\vk}{(2\pi)^D}\, \omega_\tk\, \mathrm{Re}\big[\tilde{g}_I(\vk)\tilde{g}_J^*(\vk)\big]\, \big(1 + 2 n_{T}(\omega_\tk)\big),\nonumber\\
    \langle\{\hat \phi_{f_I}, \hat{\pi}_{g_J}\}\rangle_{\beta} &= -\int \frac{\dif^D\vk}{(2\pi)^D}\, \mathrm{Im}\big[\tilde{f}_I(\vk)\tilde{g}_J^*(\vk)\big]\, \big(1 + 2 n_{T}(\omega_\tk)\big),
    \label{eq:ThermalCovariance}
\end{align}
\end{widetext}
with $n_T(\omega)=(\ee^{\omega/T}-1)^{-1}$ the Bose--Einstein distribution. The last line vanishes identically for real smearing functions, since its integrand is odd under $\vk\to-\vk$. Temperature enters only through the factor $2n_T(\omega_\tk)$, which weights each momentum by the thermal noise it carries and vanishes in the vacuum, characterized by $T=0$. 

\emph{Logarithmic negativity.} We quantify the entanglement between two {subsystems}, $A$ and $B$, containing $N_A$ and $N_B$ modes, respectively, using the logarithmic negativity (LN). The LN is a computable entanglement monotone that upper-bounds distillable entanglement and has the operational interpretation of being the exact entanglement cost under operations that preserve the positivity of the partial transpose (PPT)~\cite{Vidal:2002zz,Plenio:2005cwa,Audenaert:2002cct} for all Gaussian states. In this case, it is obtained directly from the covariance matrix as
\begin{equation}
    E_{\mathcal{N}} = \sum_{I=1}^{N}\max\{0,- \log_2 \tilde \nu_I\}, 
    \label{eq:LN}
\end{equation}
where $N= N_A + N_B$ and $\tilde \nu_I$ are the symplectic eigenvalues of the partially transposed covariance matrix $\tilde{\bm\sigma} = \bm T_B \bm \sigma \bm T_B$, with $\bm T_B = \mathbb{I}_{2N_A} \oplus \bm \Sigma_{N_B}$ and $\bm \Sigma_{N_B} = \oplus_{N_B}\, \sigma_z$ implementing the partial transposition at the level of the covariance matrix---corresponding to a sign flip of the momenta in subsystem $B$~\cite{Serafini2017}. A positive $E_{\mathcal N}$ certifies entanglement. For Gaussian states in a $1+N$ bipartition, the PPT criterion is also sufficient for separability, so a vanishing LN implies separability~\cite{Simon:1999lfr,Werner:2000pxg}. This is not the case for multimode partitions, where bound entangled states can have vanishing LN~\cite{Werner:2000pxg,Klco:2021cxq}. Two properties of the LN are relevant for the discussion below. First, $E_{\mathcal N}$ is non-increasing with temperature; thermal noise can degrade entanglement, but never produce it. Second, $E_{\mathcal N}$ is a non-linear, non-negative function of $\bm\sigma$ with a hard boundary at zero, which has consequences for how experimental uncertainties propagate to it (App.~\ref{subsubsec:detectability_frontier}).

\subsection{Where the entanglement is: the choice of modes matters}
\label{sec:ModeChoice}

The finite-mode description turns the existence results stemming from the Reeh--Schlieder theorem~\cite{Reeh:1961ujh} into quantitative and operational questions: how much vacuum entanglement do localized modes capture, how is it distributed in space, and how does it depend on the geometry of the spacetime in which the field lives~\cite{Agullo:2023fnp,Agullo:2024har,Klco:2020rga,Ribes-Metidieri:2025nfw}.

Although the vacuum is entangled at the level of local algebras, the entanglement between two randomly chosen localized modes is typically zero or very small. It decays exponentially fast with the distance between their supports, it is exponentially suppressed by a mass gap, it becomes increasingly rare as the number of spatial dimensions grows, and it is further degraded by temperature~\cite{Agullo:2023fnp}. The bulk of the vacuum entanglement of a region is stored in modes that a naive choice rarely isolates. Recently developed tools  have made it possible to pinpoint the degrees of freedom that contribute to the entanglement in Gaussian systems~\cite{Hotta:2015yla,Trevison:2018ear}. Given any localized mode {in a pure Gaussian state}, its \emph{partner}---the unique mode that purifies it---can be constructed explicitly. In free quantum field theories with infinite spatial domain, the partner of a localized mode is not compactly supported, and its spatial profile reveals how its entanglement is distributed over the rest of space~\cite{Hotta:2015yla,Trevison:2018ear,Hackl:2019hfl,Ribes-Metidieri:2025nfw}. For a given pair of regions, \emph{negativity cores} identify the pairs of modes---one supported in each region---that concentrate the negativity between the two regions~\cite{Klco:2021cxq,Pye:2026siw,Pye:2026ehc,Agullo:2023fnp}. Related constructions on the lattice have quantified how the entanglement of a region is organized geometrically~\cite{Klco:2020rga,Karpishkov:2020brv}. Finally, part of the entanglement between localized modes is bound and invisible to the LN~\cite{Klco:2021cxq}. For fields in (the cosmological patch of) de Sitter spacetime, {entanglement between arbitrary spacelike-separated, localized modes has been shown to decrease} with the spacetime curvature. 

These localized-mode results are precisely what makes an experiment conceivable. A tomographic reconstruction of a quantum field must be complemented with the knowledge of which modes encode the entanglement. Quantum fluid simulators are natural platforms where such explorations are becoming feasible by measuring  their collective excitations---these are described by a quantum scalar field, often  called the acoustic field, as discussed in Sec.~\ref{sec:QFTinFluids}. 

We expect entanglement to depend strongly on the choice and geometry of these localized modes. The strategy we adopt below combines recent advances in quantum fluid tomography with the tools developed above. Using the results described above to inform a choice of local modes will lead to detectable entanglement between two subsystems, which would be completely covered by thermal noise for other configurations. Following~\cite{Agullo:2023fnp}, we focus on modes supported in concentric regions, and consider multimode systems, which are more resilient to thermal noise. Combining this strategy with possibilities offered by different fluid platforms, several of the local-mode predictions mentioned above become experimentally testable: the growth of the LN with the number of modes, its decrease with temperature, its dependence on the mass, and the effect of curvature in fluid configurations with inhomogeneities or time-dependence in their speed of sound or velocity profile. Despite the theoretical progress, none of these predictions has been tested so far. The rest of the paper shows how quantum fluids can change this.

\section{Quantum fluids as simulators of a scalar field in Minkowski spacetime}
\label{sec:QFTinFluids}

Fluctuations in homogeneous quantum fluids admit an effective description in terms of a quantum scalar field in Minkowski spacetime~\cite{Barcelo:2026vlr}. In this section we outline the correspondence between fluid and field variables underlying this description. Building on this correspondence, in Sec.~\ref{sec:MeasurementAndDetectability} we propose a protocol to detect entanglement between localized modes of the acoustic field by taking advantage of modern state-reconstruction techniques in atomic BEC and polariton experiments.

Quantum fluids are many-body systems which, at a macroscopic level, display fluid-like behavior and quantum features, such as phase coherence or quantized vortices~\cite{Barenghi2026}; Bose--Einstein condensates~\cite{pitaevskii2016bose} and quantum fluids of light~\cite{Carusotto:2012vz} are prominent examples. Many bosonic quantum fluids admit a mean-field regime in which a single quantum state is macroscopically occupied and the dynamics is well described by a Gross--Pitaevskii-type equation (GPE)
\begin{equation}
    \ci\hbar\partial_t\Psi_0=\lr{-\frac{\hbar^2}{2m}\nabla^2+V_{\rm ext}+g |\Psi_0|^2}\Psi_0,
    \label{eq:GPE}
\end{equation}
where $m$ is the mass of the constituents, $V_{\rm ext}$ the external potential, $g$ the strength of their effective two-body interactions, and $\Psi_0$ the order parameter---heuristically, the wavefunction of the macroscopically occupied state, normalized so that $|\Psi_0|^2$ is the density of the fluid.

Writing $\Psi_0=\sqrt{n_0}\,\ee^{\ci\theta_0}$ in terms of the mean-field density $n_0$ and phase $\theta_0$, and defining the velocity field $\vtv\coloneqq \hbar\vna\theta_0/m$, the real and imaginary parts of Eq.~\eqref{eq:GPE} become the continuity and Euler equations of an isolated, inviscid, and irrotational fluid
\begin{align}
    &\partial_t n_0+\vna \cdot \lr{n_0\vtv}=0,
    \label{eq:Continuity}
    \\
    &(\partial_t+\vtv \cdot \vna) \vtv =- \vna\lr{\frac{V_{\mathrm{ext}}}{m}+\frac{gn_0}{m}\lr{1-Q_\xi}},
    \label{eq:Euler}
\end{align}
with $Q_\xi\coloneqq \xi^2\,\nabla^2\sqrt{n_0}/\sqrt{n_0}$ a quantum contribution to the interaction energy. This contribution is parametrically controlled by the healing length of the condensate
\begin{equation}
\xi\coloneqq \frac{\hbar}{\sqrt{2 m g n_0}}\,,
\label{eq:HealingLength}
\end{equation}
the scale at which the microscopic structure of the fluid strongly modifies its continuum collective description. In particular, for inhomogeneities of scales much larger than $\xi$, where $Q_\xi$ can be neglected, the fluid is effectively barotropic---its density is a pointwise function of the pressure, and not of its derivatives. This is called the acoustic (or relativistic) regime of the fluid. In this regime, linear density--phase fluctuations of the fluid are described by a massless scalar field obeying a Klein--Gordon equation on an effective Lorentzian spacetime, whose metric is set by the  flow velocity and the speed of sound of the fluid---playing the role of the speed of light. This is a central result in analogue gravity: the propagation of sound in quantum fluids mimics the propagation of quantum fields in curved spacetime~\cite{Visser:1997ux,Barcelo:2026vlr}. This correspondence has been used to study several phenomena predicted by QFT in curved spacetime in quantum fluid laboratories, including cosmological pair creation~\cite{Hung:2012nc,Eckel:2017uqx,Viermann2022Nature,Sparn2024PRL}, Hawking radiation~\cite{Steinhauer:2015saa,MunozdeNova:2018fxv,Nguyen:2015ilv,Jacquet:2021scv}, superradiance~\cite{Torres:2016iee} and Casimir physics~\cite{Jaskula:2012ab}. We remark that the effective Lorentzian metric does not satisfy the Einstein equations, but rather it is dictated by the dynamics of the fluid background. What fluids offer is a realization of a field theory in a given fixed spacetime metric, which can be tuned by engineering specific fluid profiles. Among the possibilities, flat homogeneous spacetimes are implemented via a homogeneous and stationary fluid configuration.

Quantum fluctuations around the mean-field configurations $n_0$ and $\theta_0$ can be described perturbatively by writing $n=n_0(1+\eta)$ and $\theta=\theta_0+\varphi$, and linearizing Eqs.~\eqref{eq:Continuity}--\eqref{eq:Euler} for $(\varphi,\eta)$. By doing so, one arrives at the result that these are a canonically conjugate pair which play the role of a scalar field and its momentum. If the background fluid is homogeneous (i.e. $n_0$ and $\vtv$ are constant) the dynamics of phase fluctuations in the fluid's rest frame is governed by the equation
\begin{equation}
    \partial_t^2\varphi-\cs^2\lr{1-\frac{\xi^2}{2}\nabla^2}\nabla^2\varphi=0,    \label{eq:BogoliubovEq}
\end{equation}
whose plane-wave solutions obey the Bogoliubov dispersion relation~\cite{Bogolyubov:1947zz}
\begin{equation}
    \omega_\tk^2=\cs^2 \tk^2\lr{1+\frac{\tk^2\xi^2}{2}},
    \label{eq:BogoliubovDispersion}
\end{equation}
and where we have defined the speed of sound of the condensate as
\begin{equation}
\cs\coloneqq\sqrt{\frac{gn_0}{m}}.
\label{eq:SoundSpeed}
\end{equation}
For wavelengths much longer than the healing length, $\tk\xi\ll1$, the dispersion is approximately linear, and Eq.~\eqref{eq:BogoliubovEq} becomes the massless Klein--Gordon equation in Minkowski spacetime,
\begin{equation}
    \left(\partial_t^2-\cs^2\nabla^2\right)\varphi=0,
    \label{eq:KGEquationPhase}
\end{equation}
with the speed of sound defining the causal sound cones.

The fluctuations are quantized as a relativistic field by imposing the equal-time commutation relations 
\begin{equation}
    [\hat\varphi(t,\vx),\hat\eta(t,\vx')]=-\frac{\ci}{n_0}\, \delta^D(\vx-\vx'),
    \label{eq:CCRDensPhase}
\end{equation}
with $\hat\varphi$ and $\hat\eta$ commuting among themselves. The canonically normalized field and momentum of Sec.~\ref{sec:VacEntLocalModes} are

\begin{equation}
        \hat\Phi=\frac{\hbar}{\sqrt g}\,\hat\varphi,\qquad \hat\Pi=-\sqrt g\,n_0\,\hat\eta,
    \label{eq:Dictionary}
\end{equation}
for which the acoustic Hamiltonian takes the form of Eq.~\eqref{eq:FieldH} with $m=0$ and in natural acoustic units ($\hbar=\cs=1$). 

A localized mode of the acoustic field is thus a pair $(\hat\Phi_f,\hat\Pi_g)$ built from the phase and density fluctuations smeared with functions of compact support $f$ and $g$. Its correlations in the vacuum or in a thermal state are given by Eq.~\eqref{eq:ThermalCovariance}. If the fluid is in its ground state, the state for long-wavelength phonons is analogous to the Minkowski vacuum. At finite temperature, it is the corresponding thermal state.

Two scales, one ultraviolet (UV) and one infrared (IR), limit the regime in which this description is reliable, and both play a central role in our analysis and results. 

In the UV we define a scale $\tk_\xi$ that delimits the regime where density--phase fluctuations behave relativistically. The deviation from a linear relativistic dispersion is controlled by $\xi$, and we denote by $\tk_\xi$ the wavenumber at which $\omega_\tk$ departs from the relativistic dispersion $\cs\tk$ by $10\%$---i.e. $\tk_\xi\xi\simeq0.65$ for the definition in Eq.~\eqref{eq:HealingLength}. In our analysis we require that the smearing functions have most of their support in Fourier space below $\tk_\xi$ (Sec.~\ref{sec:modes}). We remark that our criterion is slightly more conservative than $\tk\xi<1$, the one typically used to define the acoustic relativistic regime (see e.g.~\cite{Barcelo:2026vlr}). At the operational level, this UV cutoff imposes a minimum size for the smearing functions, as well as constraints on their shape, in order to ensure that the chosen modes are well described by relativistic dynamics.

In the IR, we model finite-size effects by a dimension-dependent cutoff $\tk_{\rm IR}$ in the momentum integrals, which takes the form
\begin{equation}
    \tk_{\rm IR}=\frac{2\pi}{(V_{\rm sys} B_D)^{1/D}}\,.
    \label{eq:IRCutoff}
\end{equation} 
Here $V_{\rm sys}$ is the $D$--dimensional volume of the system and $B_D=\pi^{D/2}/\Gamma(D/2+1)$, with $\Gamma$ the Euler gamma function, gives the volume of a $D$--dimensional ball of radius $R$ as $V=B_D R^D$ (e.g. for one and two dimensions $B_1=2$, $B_2=\pi$).  

The intuition for this IR cutoff is the following. When the total number of atoms in the system is constant we need to remove the zero-mode density fluctuations. Boundary conditions quantize the modes, and the zero mode occupies a region in momentum space of volume $(2\pi)^D/V_{\rm sys}$. We ignore boundary conditions and work in the continuum, but we model their effect with the above IR cutoff, defined in a way that it removes a region of momentum space of volume $(2\pi)^D/V_{\rm sys}$ centered around the zero mode.\footnote{Note that the momentum space volume of a sphere of radius $\tk_{\rm IR}$ centered in the zero mode is $B_D\tk_{\rm IR}^D$. Equating this to the volume of a momentum space cell $(2\pi)^D/V_{\rm sys}$ we get Eq.~\eqref{eq:IRCutoff}.}  For a 2D disk of radius $R_{\rm sys}$, Eq.~\eqref{eq:IRCutoff} gives $\tk_{\rm IR}=2/R_{\rm sys}$, and for a 1D segment of length $L_{\rm sys}$, $\tk_{\rm IR}=\pi/L_{\rm sys}$, the wavenumber of the lowest box mode. 

The reason to use a generic cutoff instead of specific boundary conditions is that different setups need different boundary conditions which depend on specific details of the trapping. A detailed analysis aiming to optimize detectability of vacuum entanglement in a specific experiment should account for the correct boundary conditions. However, we note that we have compared the cutoff results to preliminary results obtained imposing Neumann boundary conditions at fixed atom number (zero mode not thermally populated), for the two-dimensional configurations of Sec.~\ref{sec:results} ($N=3$--$9$ with modes of size $5\xi$), and we find that our cutoff is consistently conservative with respect to the results with the boundary conditions applied. We also discuss the sensitivity of $T_{\rm c}$ to the value of the cutoff in Appendix~\ref{app:IRcutoff}.

In our computations the cutoff is applied only to the thermal part of the two-point functions, i.e.\ to the terms proportional to $n_T(\omega_\tk)$ in Eq.~\eqref{eq:ThermalCovariance}. For $\tk\to0$ the thermal occupation grows as $k_BT/\hbar\omega_\tk$, so the thermal part is dominated by the longest wavelengths, comparable to the size of the system, which are the ones sensitive to its boundaries. The vacuum part, with occupation $1/2$, is instead dominated by wavelengths of the order of the mode size, much shorter than the system, and it is not cut. In the momentum--momentum correlators, removing the region $\tk<\tk_{\rm IR}$ amounts to assuming that the zero mode of the field carries no thermal population, as is the case at fixed atom number. Appendix~\ref{app:IRcutoff} gives the details, and the term that a thermally populated zero mode adds, which we include for the one-dimensional platform of Sec.~\ref{sec:BEC1D}.

As a last remark, we note that polariton fluids are usually not confined, and their spectrum is  continuous. Hence, we do not apply the cutoff to polariton computations.

\section{Tomography of localized modes of the acoustic field}
\label{sec:MeasurementAndDetectability}

\subsection{General protocol}
\label{sec:protocol}
We propose a protocol consisting of performing quantum state tomography of a finite set of localized modes of the acoustic field, extracting the entanglement between two groups of them from the reconstructed covariance matrix. Two features make this a tractable task. First, we are only interested in finitely many modes, and second, in the regime of interest the state is Gaussian, so first moments and symmetrized two-point functions exhaust its information. Gaussianity is compatible with the linear Bogoliubov regime, and it can be tested by looking at higher-order moments if necessary, as was done for the experiment in Ref.~\cite{Schweigler:2015maa}. The steps of the protocol are the following.
\begin{enumerate}[label=(\roman*),leftmargin=*]
\item \emph{Choice of subsystem.} Fix $N$ localized modes $(\hat\Phi_{f_I},\hat\Pi_{f_I})$ by specifying their smearing functions\footnote{For simplicity  we will use smeared operators for which the field and momentum smearing functions are proportional to each other.} $f_I$, and a bipartition of them into subsystems $A$ and $B$. If data is acquired in position space, the smearing functions are implemented as weights on the pixels of the detection scheme (Fig.~\ref{fig:schematic_smeared_operators}); their supports must be large compared with $\xi$ as well as with pixel size, and must not overlap for different $I$, so that the generators satisfy Eq.~\eqref{eq:CCR}. If data is acquired in momentum space, the weights are obtained from discretizing their Fourier components with the experimental resolution in momentum space.
\item \emph{Data.} Measure, over many repetitions of the same preparation, the correlations needed to build the three blocks of the covariance matrix in Eq.~\eqref{eq:CovarianceMatrix}. How this is done depends on the platform. In condensates there are two possible methods: state reconstruction via interferometry~\cite{Gluza:2019rgx,Tajik:2022ycs}, and density measurements together with controlled imprinted dynamics that allows one to recover phase data~\cite{Hung:2012nc,Viermann2022Nature,Sparn2024PRL,Agullo:2024lry}. In fluids of light both quadratures are measured directly~\cite{Karr2004SqueezingPolaritons,Bramati2007CorrelatedPolaritons,Boulier:2014us,2020FreqResolvedHomodyne,2021BalancedHomodinePolaritons,2023TimeResolvedHomodyne,Brune:2025wz}.
\item \emph{Consistency checks.} Verify that the reconstructed $\bm\sigma$ satisfies $\bm\sigma+\ci\bm\Omega\geq0$ within error and that it has the correlation structure expected for the modes of interest (e.g. homogeneity and isotropy). Gaussianity can be verified by acquiring higher-order correlation data. Detection efficiency and finite resolution enter at this stage as Gaussian channels acting on $\bm\sigma$.
\item \emph{Entanglement.} Compute the symplectic eigenvalues of the partially transposed covariance matrix and $E_{\mathcal N}$ from Eq.~\eqref{eq:LN}, with confidence intervals obtained by resampling. In an experiment, this consists  of bootstrapping the measured shots. In a data set of $M$ shots, bootstrapping consists of building many artificial data sets of $M$ shots each \emph{with replacement}---each draw is made from the full original set, so that a given shot may appear several times in an artificial set and others not at all. The full reconstruction is repeated on each artificial set, and the distribution of the resulting values of the observable of interest, here $E_{\mathcal N}$, provides its confidence intervals. When modeling an experiment, resampling is implemented by the Monte Carlo propagation of App.~\ref{subsubsec:detectability_frontier}, which plays the same role with the shot-to-shot fluctuations replaced by a choice of noise model. Entanglement is detected when the interval of $\tilde\nu_{\min}$ obtained in this way lies below one, and the computed LN quantifies it. Close to the separability boundary the errors bias $\tilde\nu_{\min}$ downwards, and $E_{\mathcal N}$ upwards (Appendix~\ref{subsubsec:detectability_frontier}), so that the significance of a detection there should be checked against separable states compatible with the data.
\end{enumerate}
We remark that no assumption about the temperature, the losses or the detector efficiency enters the reconstruction, and all of them are automatically accounted for in the reconstructed $\bm\sigma$. The protocol is also not restricted to homogeneous fluids; the same steps give access to the entanglement structure of the acoustic field on the effective curved spacetimes usually used in analogue gravity (Sec.~\ref{sec:outlook}). We now describe a detailed implementation of the protocol in the two platforms where its realization is feasible with current techniques.

\subsection{Atomic Bose--Einstein condensates}
\label{sec:BECprotocol}

In a Bose--Einstein condensate at rest in the laboratory, the long-wavelength fluctuations of the acoustic field (a.k.a. phonons) realize the massless scalar field of Sec.~\ref{sec:QFTinFluids}~\cite{Garay:1999sk}; in its Minkowski vacuum if the gas is in its ground state, and in a thermal state at the temperatures of actual experiments. To account for the effects of temperature in real experiments, we analyze the  latter case in Sec.~\ref{sec:results} for the effectively two-dimensional (2D) condensates of Refs.~\cite{Viermann2022Nature,Sparn2024PRL,Chen:2021xhd}, and for the effectively 1D (quasi)condensates of Ref.~\cite{Tajik:2022ycs}.

The observable in the 2D experiments is the atomic density, measured destructively by absorption imaging with a resolution of one to two healing lengths. Repeated realizations with identical preparation give the mean density $n_0$ at each pixel and, from it, the density contrast $n/n_0-1=\eta$ of each realization, whose two-point correlations are the data of the protocol. A set of repeated measurements allows one to reconstruct the density--density block of $\bm\sigma$ at one instant, but not the phase. The missing blocks are obtained from repeating identical measurements for identically prepared states at different times. By imprinting controlled dynamics to the condensate, the time evolution of the density correlations, together with the equations of motion, allow one to determine the full covariance matrix~\cite{Agullo:2024lry}. The relative uncertainties achieved in Refs.~\cite{Viermann2022Nature,Sparn2024PRL,PrivComm} on the spectrum allow to reconstruct the covariance elements in momentum space to about $5\%$ relative uncertainty. The noise model we use in Sec.~\ref{sec:results} acts on localized field modes. We adopt $\epsilon_{\rm r}=0.1$, a reference value that gives detection temperatures close to those of errors of $5\%$ in momentum space (see Appendix~\ref{subsubsec:detectability_frontier} for details).

In the one-dimensional experiments of Refs.~\cite{Gluza:2019rgx,Tajik:2022ycs}, the phase is measured via the interference of two tunnel-coupled 1D (quasi)condensates held in a double-well potential on an atom chip. The two gases are released, expand, overlap and interfere, with the interference fringes, imaged after about $16$~ms of time of flight, providing the phase along the system, with $3\,\mu$m pixels (about $12\xi$ in the experiment). Repeated shots thus give the phase--phase block of $\bm\sigma$ directly, while the density--density and phase--density blocks follow, exactly as above, from the time evolution of the measured correlations under known dynamics~\cite{Gluza:2019rgx}. This is the state reconstruction used in Ref.~\cite{Tajik:2022ycs} to measure the mutual information between regions, and the protocol of Sec.~\ref{sec:protocol} applies to it directly.
\subsection{Quantum fluids of light}
\label{sec:polaritonprotocol}

Exciton-polaritons are the hybrid light--matter quasiparticles that form when the photons of a semiconductor microcavity strongly couple to the excitons---bound electron-hole pairs---of quantum wells embedded in it~\cite{HaugKoch2009,Hopfield1958,Weisbuch1992,SanvittoKenaCohen2016,Basov2025}. Under an incident continuous-wave quasi-resonant laser pump, they form a two-dimensional quantum fluid of light with drive and dissipation~\cite{Carusotto:2012vz}. Their mean field is described by a driven--dissipative generalization of Eq.~\eqref{eq:GPE}. Their homogeneous steady states are characterized by an S-shaped bistability curve~\cite{Baas2004,Carusotto:2012vz}, which relates the pump intensity to the density of the fluid. The photons leaking out of the cavity carry the information about the intracavity fluid, and coherent-probe spectroscopy characterizes its mean field and collective excitations~\cite{Claude2022,Claude2023}. In a homogeneous fluid pumped quasi-resonantly at normal incidence, its long-wavelength fluctuations obey a dissipative generalization of Eq.~\eqref{eq:KGEquationPhase} with a mass term $m^2_{\rm eff}\varphi$ that originates in the drive. The mass is controlled by the position along the bistability curve~\cite{Falque:2023ctx} and vanishes at its upper turning point, where the spectrum is gapless~\cite{Claude2022,Claude2023}.

State tomography of this field is available through mode-resolved homodyne detection of the emitted light~\cite{Karr_2004,Lvovsky:2009zz}. Input--output relations link the emitted light to the intracavity field~\cite{WallsMilburn2008}, and homodyne detection with a local oscillator phase-locked to the coherent mean field gives access to both optical quadratures~\cite{Luders2021,Luders2023}. Through Bogoliubov theory, the optical quadratures can be mapped into the density--phase variables of Sec.~\ref{sec:QFTinFluids}. The modes accessed in this way are finitely resolved either in position or momentum space. In particular, local modes with prescribed smearing functions can be selected either optically, by shaping the local oscillator~\cite{Fabre2019_HomodineReview,Lassen_SpatialTomography2007,LaVolpe_ModernHomodineSpatioTemporalModulation_2020}, or numerically, by weighting pixel-resolved quadrature data~\cite{Beck_SpatialHomo2000,Dawes_ModeOptimization2003,Ferrini_MultiPixelHomodine2013}. The mean-field quantities needed to fix the conversion ($n_0$, $\theta_0$, $\cs$, $\xi$ and the Hopfield coefficients) are routinely measured~\cite{Claude2022,Claude2023}, and the detection efficiency enters as a Gaussian loss channel on $\bm\sigma$. In this sense, tomography is more developed in fluids of light than in condensates.

Two features distinguish this platform from condensates. First, the mass of the acoustic field is tunable, which gives access to the mass dependence of localized entanglement (Sec.~\ref{sec:ModeChoice}). Second, and more importantly, the field is an open quantum system, and the steady state of the acoustic field is neither the Minkowski vacuum nor a thermal state at the temperature of the sample. Losses act on the polariton field, whose steady state is not the vacuum of the Bogoliubov quasiparticles: the steady state carries a population of phonons. {Ref.~\cite{Busch:2013gna} characterized this steady state via} a quantum Langevin description of the fluid coupled to the electromagnetic field outside the cavity, taken in its vacuum state. In the linearized (Bogoliubov) description, the fluctuations are driven by the Gaussian noise of this vacuum, so their steady state is Gaussian and  determined by its two-point functions. For a homogeneous fluid at rest, these are diagonal in momentum and depend only on the absolute value $\tk$ of their wavevector $\vk$. Defining $\langle\{\hat X_{\vk},\hat Y_{\vk'}\}\rangle=(2\pi)^D\delta^D(\vk+\vk')\,S_{XY}(\tk)$ with $X,Y\in\{\Phi,\Pi\}$ in~\eqref{eq:Dictionary}, the functions $S_{XY}$ found in Eq.~(42) of Ref.~\cite{Busch:2013gna} for a homogeneous fluid at the turning point read in our notation
\begin{align}
S_{\Phi\Phi}&=\frac{gn_0}{\cs^2\tk^2}\Big(\frac{4\omega_\tk^2}{\gamma^2+4\omega_\tk^2}+\tk^2\xi^2\Big),\nonumber\\
S_{\Pi\Pi}&=\frac{gn_0\,\cs^2\tk^2}{\omega_\tk^2}\Big(\frac{2\gamma^2+4\omega_\tk^2}{\gamma^2+4\omega_\tk^2}+\tk^2\xi^2\Big),\label{eq:Spolaritons}\\
S_{\Phi\Pi}&=\frac{2gn_0\,\gamma}{\gamma^2+4\omega_\tk^2},\nonumber
\end{align}
where $\gamma$ is the decay rate of the polariton population into photons escaping the cavity, and $\omega_\tk$ is given by Eq.~\eqref{eq:BogoliubovDispersion}; in the notation of Ref.~\cite{Busch:2013gna}, $\Gamma=\gamma/2$ and $mc^2=gn_0$. The covariance matrix of localized modes follows from Eq.~\eqref{eq:ThermalCovariance} with $(1+2n_T)/\omega_\tk\to S_{\Phi\Phi}$, $\omega_\tk(1+2n_T)\to S_{\Pi\Pi}$, and an additional field--momentum term 
$$\int\frac{\dif^D\vk}{(2\pi)^D}{\rm Re}\big[\tilde f_I(\vk)\tilde g_J^*(\vk)\big]S_{\Phi\Pi}$$
which vanishes in thermal states. These are the correlations we use in Sec.~\ref{sec:polaritons_results}. They do not include effects of the dark exciton reservoir~\cite{Stepanov_2019_reservoir} or of the phonons of the semiconductor lattice~\cite{frerot2024phonons}, which is at $\simeq4$~K in the samples of Ref.~\cite{Claude2023}.

\begin{figure}[t]
    \centering
    \includegraphics{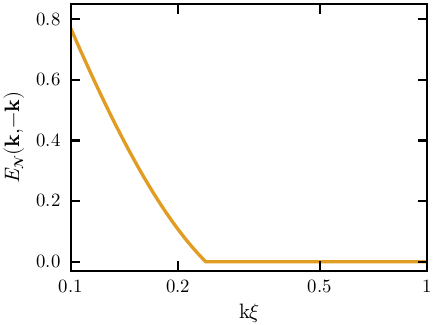}
    \caption{Logarithmic negativity of the $(\vk,-\vk)$ pairs of Bogoliubov quasiparticles in the steady state of a resonantly driven polariton fluid at the sonic point, as a function of $\tk\xi$, for the parameters of Ref.~\cite{Claude2023}. The axis starts at $\tk\xi=0.1$, just above $2/R_{\rm sys}\simeq0.094/\xi$. Longer wavelengths do not fit in the fluid. The pairs that the fluid can host carry $E_{\mathcal N}\lesssim0.8$, and their entanglement vanishes for $\tk\xi\gtrsim0.24$.}
    \label{fig:pol_kmk}
\end{figure}

Unlike in the analogue Minkowski vacuum of BECs, the steady state of the acoustic field for polariton fluids found in Eq.~\eqref{eq:Spolaritons} contains entanglement between pairs of acoustic modes $(\vk,-\vk)$. In quantum information terminology, each pair is in a thermal two-mode squeezed state with occupation $v_\tk^2$ and anomalous correlation $u_\tk v_\tk\,\gamma/(\gamma^2+4\omega_\tk^2)^{1/2}$~\cite{Busch:2013gna}, where $u_\tk$, $v_\tk$ are the Bogoliubov coefficients relating the polaritonic field and its acoustic field excitations, with $v_\tk^2=(\hbar^2\tk^2/2m+gn_0)/(2\hbar\omega_\tk)-1/2$ and $u_\tk^2-v_\tk^2=1$. The pair is entangled only if $2v_\tk\omega_\tk<\gamma$. We show this in Fig.~\ref{fig:pol_kmk} for the parameters of Ref.~\cite{Claude2023}.

\providecommand{\figplaceholder}[3][\linewidth]{\fbox{\parbox[b][#2][c]{\dimexpr#1-2\fboxsep-2\fboxrule\relax}{\small\sffamily\raggedright\textbf{Figure to be made.} #3}}}

\begin{figure*}[t!]
    \centering
    \includegraphics{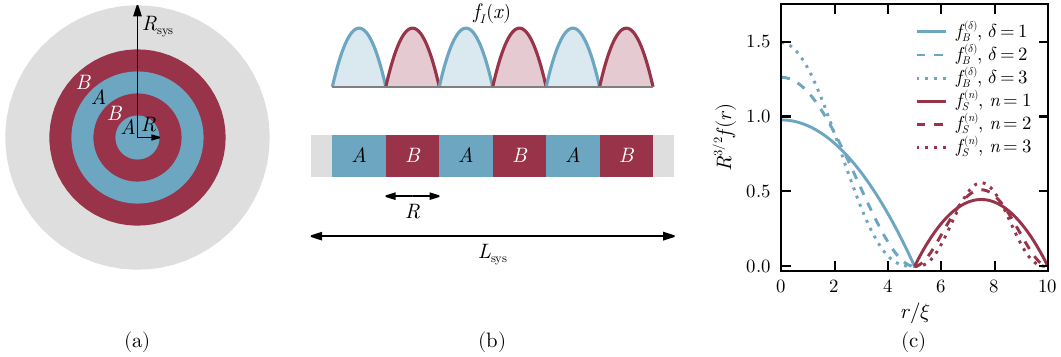}
    \caption{Localized modes and bipartition. (a) A ball of radius $R$ and $N_S$ concentric shells of width $R$, with contiguous supports, inside the homogeneous region of the fluid (gray, radius $R_{\rm sys}$). The modes are assigned alternately to subsystem $A$ (light blue) and subsystem $B$ (burgundy), and $E_{\mathcal N}$ is the logarithmic negativity between $A$ and $B$. (b) In one dimension, $N$ contiguous intervals of length $R$. (c) Profiles of the smearing functions defining the ball and shell modes, for different values of the parameters $\delta$ and $n$, as functions of the distance $r$ to the center of the fluid in units of the healing length $\xi$, for $R=5\xi$ (ball radius and shell width), plotted as $R^{3/2}f$.}
    \label{fig:2d-geometry}\label{fig:concentric_disks}
\end{figure*}

\section{Detectability frontier within current experiments}
\label{sec:results}

This section asks three questions to each platform of Sec.~\ref{sec:MeasurementAndDetectability}. Are localized modes of the acoustic field entangled in the state that the platform prepares? Could the protocol of Sec.~\ref{sec:protocol} detect this entanglement, assuming an error model of the reconstructed covariance matrix? And how far is each platform from that point today? For BECs, we answer the first using the critical temperature $T_{\rm c}$ at which the LN of the noise-free state vanishes, the second computing the temperature $T_{3\sigma}$ below which the entanglement is detected at $3\sigma$ within our assumed error model, and the third by comparing both $T_{\rm c}$ and $T_{3\sigma}$ with the temperature reported in each experiment $T_{\rm exp}$. For polariton fluids, whose steady state is not thermal, the question shifts towards mode size and precision given the platform's steady-state parameters.

The main outcomes of this analysis are the following. Subsystems made of several modes are much more entangled than a single pair. In BECs, with the two subsystems containing as many modes as fit in each condensate, $T_{\rm c}$ and $T_{3\sigma}$ lie a factor of $1.5$--$3$ below $T_{\rm exp}${---we remark that $T_{3\sigma}$ rests on our Gaussian error model, not tailored to any of these experiments, but $T_{\rm c}$ does not}. For polaritons, a precision below 13\% on the reconstructed second moments allows for detection of entanglement at $3\sigma$ with the reported parameters of Ref.~\cite{Claude2023}. Homodyne detection reconstructs second moments of optical fields with statistical errors below 1\% of the vacuum variance~\cite{DAuria2009}, and the smallest symplectic eigenvalue with even greater precision~\cite{Zhu2026}. According to our noise model, a $3\sigma$ detection then requires that the conversion from the emitted light to the intracavity acoustic field (Sec.~\ref{sec:polaritonprotocol}) keeps the errors on the reconstructed second moments below 13\%, and that the excitonic reservoir~\cite{Stepanov_2019_reservoir} and the lattice phonons~\cite{frerot2024phonons}, absent from our model of the steady state, do not lower this threshold.

The contents of the section are organized as follows: Section~\ref{sec:modes} defines the modes and the bipartition, Sec.~\ref{sec:merit} discusses two relevant temperature scales for assessing detectability and how to read the figures in the rest of the section, Secs.~\ref{sec:BEC2D}--\ref{sec:polaritons_results} give the results for each platform, Sec.~\ref{sec:robust} their robustness and limitations, and Sec.~\ref{sec:screening} derives a temperature-based screening criterion for BECs.

\subsection{Modes and bipartition}
\label{sec:modes}

Consider a fluid with a homogeneous region of radius $R_{\rm sys}$ (of length $L_{\rm sys}$ in one dimension). We use $N=N_S+1$ localized modes with contiguous supports: a ball of radius $R$ around the center of the homogeneous region, and $N_S$ concentric shells of width $R$ around it (Fig.~\ref{fig:2d-geometry}a); the construction applies to fluids of any spatial dimension $D$. In the one-dimensional platform we use instead $N$ contiguous intervals of length $R$ (Fig.~\ref{fig:2d-geometry}b and Sec.~\ref{sec:BEC1D}). We build the modes as in Eq.~\eqref{eq:SmearedOperators}. The ball mode is defined by the non-negative, rotationally symmetric function
\begin{equation}
    f_B^{(\delta)}(\vec x) =
    \mathcal{N}_BR^{-(D+1)/2}\left( 1- \frac{|\vec x|^2}{R^2}\right)^{\delta}\Theta\left(1 - \frac{|\vec x|}{R} \right),
\label{eq:f_ball}
\end{equation}
and a shell of inner and outer radii $R_{\mathrm{in}}$ and $R_{\mathrm{out}}=R_{\mathrm{in}}+R$ by
\begin{equation}
\begin{split}
    f_S^{(n)} (\vec x) =\mathcal N_S & R^{-(D+1)/2} \left(\frac{|\vec x|-R_{\mathrm{in}}}{R}\right)^n\left(\frac{R_{\mathrm{out}} -|\vec x|}{R}\right)^n \\ &\times \Theta \left(|\vec x| - R_{\mathrm{in}}\right) \Theta \left(R_{\mathrm{out}} - |\vec x| \right),
\label{eq:f_shell}
\end{split}
\end{equation}
where $\Theta$ is the Heaviside step function, $R$ represents both the radius of the ball and the width of the shells, $\delta>0$ and the positive integer $n$ control the degree of differentiability at the boundary of the support (Fig.~\ref{fig:2d-geometry}c), and $\mathcal{N}_B$ and $\mathcal N_S$ are normalization constants. For the conjugate momenta we take $g=Rf$, with the normalization $\int\dif^Dx\,f\,g=1$. Unless stated otherwise we take $\delta=2$ and $n=1$.

The modes are assigned alternately to two subsystems. In two dimensions, subsystem $A$ contains the ball and the even shells, and $B$ the odd shells (Fig.~\ref{fig:2d-geometry}a). In one dimension each subsystem is made from grouping alternating modes with the ball profile, $\delta=1$, and radius $R/2$ centered on the interval (Fig.~\ref{fig:2d-geometry}b). In both cases $A$ and $B$ have respectively $(N+1)/2$ and $(N-1)/2$ modes for $N$ {odd} and $N/2$ modes each for $N$ even.
Throughout this section, $E_{\mathcal N}$ denotes the logarithmic negativity between $A$ and $B$, defined in Eq.~\eqref{eq:LN}, computed from the covariance matrix of the $N$ modes.

We will compare temperatures with the scale at which the thermal energy equals the energy of a phonon of wavenumber $1/R$
\begin{equation}
    T_R\coloneqq\frac{\hbar\cs}{k_B R}.
    \label{eq:Tscreening}
\end{equation}

\begin{figure*}[t]
    \centering
    \includegraphics{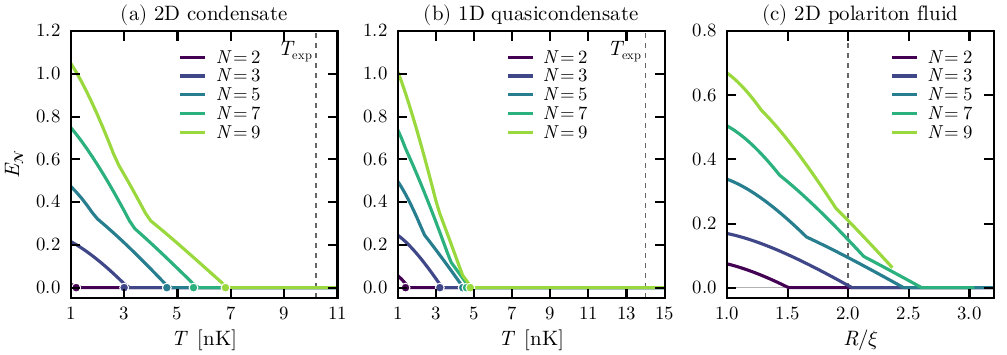}
    \caption{The plots show the logarithmic negativity between two subsystems $A$ and $B$ of the acoustic field, defined as in Sec.~\ref{sec:modes}, in the respective steady states for each platform. LN increases with the number of modes. (a) Two-dimensional condensate of Sec.~\ref{sec:BEC2D} (parameters of Ref.~\cite{Sparn2024PRL}): ball and $N_S$ shells of size $5\xi$, in the state corresponding to applying the contraction--expansion cycle to a prepared thermal state. (b) One-dimensional (quasi)condensate of Sec.~\ref{sec:BEC1D} (parameters of Ref.~\cite{Tajik:2022ycs}): $N$ contiguous intervals of length $R=12\xi$, thermal state. (c) Polariton fluid of Sec.~\ref{sec:polaritons_results} (parameters of Ref.~\cite{Claude2023}): ball and $N_S$ shells, of varying size.
    For BECs in (a) and (b) LN is plotted against temperature. Dots on the temperature axis mark the temperature $T_{\rm c}$ above which entanglement vanishes. The dashed line is the reported temperature in each platform $T_{\rm exp}$. For polaritons in (c) LN is plotted against $R$, the radius of the ball and the width of the shells of the chosen modes; each curve ends where the configuration no longer fits in the fluid. In (c), the dashed line marks $R=2\xi$. The three panels show the same numbers of modes $N$.}
    \label{fig:noisefree}\label{fig:1D_LN}\label{fig:LN_vs_W_polaritons}
\end{figure*}

Three aspects of our mode choice matter for what follows:
\begin{enumerate}[label=(\roman*),leftmargin=*]

\item[(i)]\emph{Size.} If one aims to detect relativistic field entanglement, the modes must lie in the acoustic regime, in the sense that most of their support in Fourier space must be below $\tk_\xi$ (Sec.~\ref{sec:QFTinFluids}), which for these profiles requires $R\gtrsim5\xi$. On the other hand, they cannot be smaller than the imaging resolution $\Delta x$. We take the smallest size allowed by both conditions, $R=\max(\Delta x,5\xi)$, because smaller modes stay entangled up to higher temperatures. For $R=5\xi$ part of the support of the modes still lies above $\tk_\xi$; the dispersion of the fluid then adds entanglement\footnote{Note that modes of the same size have higher frequency for the Bogoliubov dispersion relation, and therefore are less affected by thermal noise. The dispersion also changes the relative weights of the field and momentum fluctuations for each $\tk$, as they depend on the corresponding frequency (Appendix~\ref{app:IRcutoff}).}, so that the results obtained using the acoustic description are conservative, because they underestimate the entanglement (Sec.~\ref{sec:robust}).

\item[(ii)]\emph{Number.} Subsystems with more modes are more entangled~\cite{Agullo:2024har}: Fig.~\ref{fig:noisefree} shows that the LN grows with $N$. It also shows that both the temperature $T_{\rm c}$ at which the LN vanishes in BECs, and the mode size at which it vanishes in polariton fluids, grow with $N$. This is the lever that we use throughout, taking in each platform as many modes as fit in the homogeneous region. 

\item[(iii)]\emph{Shape.} Equations~\eqref{eq:f_ball} and~\eqref{eq:f_shell} are one choice among infinitely many with the same supports, adopted because their Fourier transforms are known in closed form, so that each entry of the covariance matrix~\eqref{eq:ThermalCovariance} reduces to a single integral over $\tk$. We take contiguous supports, with no space between neighboring modes, because the entanglement between localized modes decays quickly with their separation~\cite{Agullo:2023fnp}. {In the one-dimensional platform, where the resolution is 12$\xi$ (Sec.~\ref{sec:BEC1D}), leaving a single pixel between neighboring modes leaves no entanglement to detect (and the same would hold with pixels of $5\xi$). In the two-dimensional one, by contrast, the resolution, $1\,\mu$m~$\simeq1.6\xi$, is a third of the mode size, and the entanglement survives a gap of one resolution element between neighboring modes: the largest configuration that then fits ($N=7$) remains entangled up to $3.0$~nK {in the thermal state}, compared with $6.6$~nK for contiguous modes ($N=9$).}

The choice of mode shape is not optimized: constructions based on partner modes~\cite{Hotta:2015yla,Trevison:2018ear,Hackl:2019hfl,Agullo:2025lug,Agullo:2025dxp} or negativity cores~\cite{Klco:2021cxq,Pye:2026siw,Pye:2026ehc} capture more of the entanglement between the two regions, but the resulting modes typically have significant support in Fourier space above $\tk_\xi$, and the most convenient experimental choice need not coincide with the theoretical optimum. Our results are conservative in this respect, and finding the optimal modes for each platform is {part of the program that this work proposes to develop.}
\end{enumerate}

\subsection{Critical and detection temperatures, and how to read the results}
\label{sec:merit}

\emph{Critical temperature.} The LN between subsystems $A$ and $B$ decreases with temperature (Sec.~\ref{sec:GaussianLN}) and vanishes above a critical temperature $T_{\rm c}$, which depends on the subsystems and on the platform. Above $T_{\rm c}$ there is no (distillable) entanglement that the LN can reveal---if both subsystems contain more than one field mode, a vanishing LN does not exclude bound entanglement (Sec.~\ref{sec:GaussianLN}).

\emph{Measurement errors.} An experiment reconstructs the covariance matrix with errors. {Their detailed form depends on the experiment: on the observables that are measured, the number of repetitions, the imaging system and the analysis that leads from the data to the second moments. We do not model any experiment at that level. We use instead an error model with a single parameter to estimate this error, by adding to each second moment an independent Gaussian error of relative size $\epsilon_{\rm r}$ (Appendix~\ref{subsubsec:detectability_frontier} explains this model in detail)}, and we propagate them to the LN by Monte Carlo (MC) sampling. Each sample is a covariance matrix that one reconstruction could return; samples that violate the uncertainty principle, $\bm\sigma+\ci\bm\Omega\geq0$, are unphysical and are discarded. At each temperature the accepted samples give a distribution of $E_{\mathcal N}$, which we summarize by its median and by the bands that contain $68.3\%$ and $99.7\%$ of the samples ($1\sigma$ and $3\sigma$). Our reference is $\epsilon_{\rm r}=0.1$; Table~\ref{tab:summary}, Fig.~\ref{fig:frontier} and Appendix~\ref{subsubsec:detectability_frontier} also show $\epsilon_{\rm r}=0.2$ for more conservative values. In two dimensions, $\epsilon_{\rm r}=0.1$ gives similar results to those obtained with the precision reported in \cite{Sparn2024PRL} momentum space  (Sec.~\ref{sec:BECprotocol}).

For polariton fluids, whose fields are measured by homodyne detection in optical modes, we take $\epsilon_{\rm r}=0.05$.

\emph{Detection temperature $T_{3\sigma}$.} For BECs prepared at $T_{\rm exp}<T_{\rm c}$, entanglement is detected at $3\sigma$ by LN when the fraction of samples with $E_{\mathcal N}>0$ is at least $99.865\%$ (the probability that a Gaussian variable lies above its mean minus $3\sigma$), or equivalently, where the lower edge of the $3\sigma$ band lies above zero, so that the measurement errors hide the entanglement in at most $0.135\%$ of the reconstructions. The detection temperature $T_{3\sigma}$ is the highest temperature at which this happens. Unlike $T_c$, which is a property of the state, it depends on the error model, and it lies below $T_c$ by definition.

\begin{figure*}[t]
    \centering
    \includegraphics{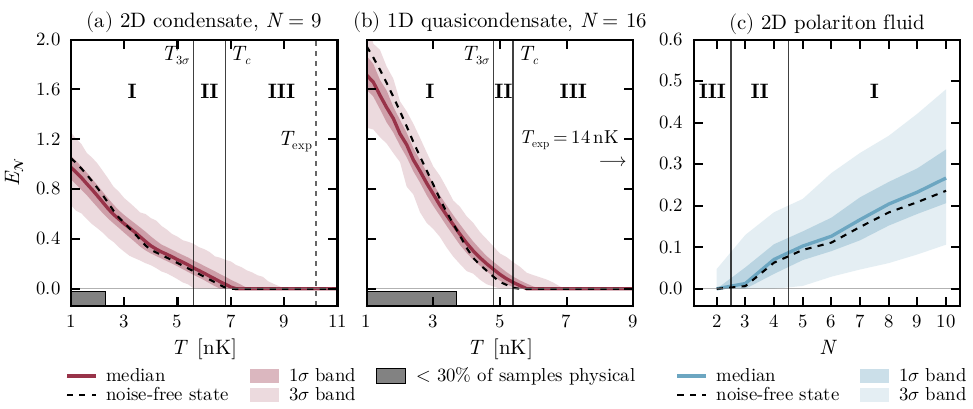}
    \caption{Outcome of the MC propagation of a relative error $\epsilon_{\rm r}$ on the reconstructed covariance matrix to the logarithmic negativity of bipartitions defined as in Sec.~\ref{sec:modes} for (a) nine modes in the 2D BEC of Ref.~\cite{Sparn2024PRL}, with $\epsilon_{\rm r}=0.1$, (b) sixteen modes in the 1D (quasi)condensate of Ref.~\cite{Tajik:2022ycs}, with thermal population of the zero mode and $\epsilon_{\rm r}=0.1$, and (c) as a function of the number of modes $N$ in the 2D polariton fluid of Ref.~\cite{Claude2023}. Solid curve: median of the reconstructed LN. Shaded: bands that contain $68.3\%$ ($1\sigma$) and $99.7\%$ ($3\sigma$) of the samples. Dashed curve: prediction without measurement errors (noise-free). In the BECs of (a) and (b), the lower edge of the $3\sigma$ band reaches zero at the detection temperature $T_{3\sigma}$, and the noise-free LN vanishes at the critical temperature $T_{\rm c}$. The two temperatures separate three regimes: (I) the modes are entangled and the entanglement is detected at $3\sigma$; (II) the modes are entangled, but the entanglement is only detected at credibility below $3\sigma$; (III) there is no entanglement that LN can capture. The median stays positive in part of regime III because the errors can fake the presence of negativity. Vertical dashed line: experimental temperature $T_{\rm exp}$. In (b), $T_{\rm exp}=14$~nK lies outside the plotted range. Gray bar: temperatures at which fewer than $30\%$ of the samples are physical, i.e., satisfy $\bm\sigma+\ci\bm\Omega\geq0$; there the bands lie below the noise-free LN (Appendix~\ref{subsubsec:detectability_frontier}). In the polariton fluid of (c) logarithmic negativity as a function of the number of modes $N$, with the MC error propagation for $\epsilon_{\rm r}=0.05$, including the error on the variance of the global mode. The number of modes takes the role of the temperature, and the three regimes appear in reverse order: (III) for $N=2$, (II) for $N=3$--$4$ and (I) for $N\geq5$. In (c) more than $98\%$ of the samples are physical for every $N$, so there is no gray bar.}
    \label{fig:bands}
\end{figure*}

\emph{How to read the detectability figures.} Before discussing the results for each platform, we explain how to read the figures that summarize them. Figures~\ref{fig:noisefree}, \ref{fig:bands} and~\ref{fig:frontier} have one panel per platform. For BECs, the two temperatures $T_{\rm c}$ and $T_{3\sigma}$ divide the temperature axis into three regimes, shown in Figs.~\ref{fig:bands}a and~\ref{fig:bands}b. For BECs prepared in a thermal state at $T\leq T_{3\sigma}$, the modes are entangled and the experiment detects it. For $T_{3\sigma}<T\leq T_{\rm c}$ the modes are entangled, but a reconstruction with this precision can only distinguish their entanglement from noise with credibility below $3\sigma$. For $T>T_{\rm c}$ there is no entanglement that LN can capture. Two features of Fig.~\ref{fig:bands} deserve a comment. First, the median of the reconstructed LN stays positive beyond $T_{\rm c}$: the errors of the reconstruction can fake the presence of negativity (at $\epsilon_{\rm r}=0.1$, in up to $\simeq96\%$ of the samples). A positive reconstructed value of $E_{\mathcal N}$ is therefore not, by itself, evidence of entanglement with significant statistical confidence; only the lower edge of the $3\sigma$ band detects it. Second, at the lowest temperatures the median falls below the theoretical value: there the state is nearly pure, most samples are unphysical, and the accepted ones are biased towards more mixed states (see Appendix~\ref{subsubsec:detectability_frontier}). The steady state of a polariton fluid has no temperature, and its panels use other control parameters: Fig.~\ref{fig:noisefree}c shows that the LN vanishes above a critical mode size, in Fig.~\ref{fig:bands}c the three regimes appear in reverse order as the number of modes grows, and in Fig.~\ref{fig:frontier}c the largest error that allows a detection takes the place of the detection temperature.

\subsection{Two-dimensional atomic BEC}
\label{sec:BEC2D}

We consider the homogeneous quasi-two-dimensional $^{39}$K condensate of Ref.~\cite{Sparn2024PRL}, held in a circular box trap. The speed of sound, $\cs=1.87(6)$~mm/s, gives a healing length $\xi=0.616\,\mu$m. The imaging resolution, $1\,\mu$m~\cite{Viermann2022Nature}, is finer than $5\xi\simeq3.1\,\mu$m, so the acoustic regime sets the mode size, $R=5\xi$, for which $T_R=4.6$~nK. The flat region of the trap, of radius $R_{\rm sys}\simeq31\,\mu$m~\cite{Liebster2025}, fits a ball and up to $N_S=8$ shells, with a margin of about one mode width ($\simeq3\,\mu$m) to the edge, where the density is not homogeneous. The temperature reported in the experiment is $T_{\rm exp}=10.2(0.2)$~nK~\cite{Sparn2024PRL}. The density-based state-reconstruction of Sec.~\ref{sec:BECprotocol} requires the contraction--expansion cycle of Appendix~\ref{app:cycle}. We take ramps of duration $0.85$~ms, for which the cycle leaves the entanglement of the thermal state almost unchanged (Sec.~\ref{sec:robust}), and all the values below refer to the state at the end of the cycle.

Figure~\ref{fig:noisefree}a shows the LN of the noise-free state, i.e., without experimental errors. Figure~\ref{fig:bands}a shows the outcome of the error propagation, with the noise model of Appendix~\ref{subsubsec:detectability_frontier} and $\epsilon_{\rm r}=0.1$. Figure~\ref{fig:frontier}a shows the critical and detection temperatures as functions of the number of modes, and Table~\ref{tab:summary} lists them. The main messages are the following.

\begin{enumerate}
    \item \emph{The number of modes is the lever.} $T_{\rm c}$ grows from $1.2$~nK for a single ball--shell pair to $6.8$~nK for nine modes, and $T_{3\sigma}$ follows it, reaching $5.6$~nK for nine modes. Each additional shell raises the detection temperature (Fig.~\ref{fig:frontier}a).
    
    \item \emph{Temperature, rather than precision, is the limiting factor.} $T_{\rm exp}$ lies above $T_{\rm c}$ even for the largest configuration that fits: at $10.2$~nK the LN of these modes vanishes, and no improvement in precision can change that. Precision matters only below $T_{\rm c}$, where it sets how close to $T_{\rm c}$ the entanglement can be detected: for nine modes, doubling the error to $\epsilon_{\rm r}=0.2$ lowers $T_{3\sigma}$ to $4.8$~nK.
    \item \emph{The distance to current experiments is a factor of about two in temperature.} This estimate is conservative in two respects, since the dispersion of the fluid adds entanglement and the mode shapes are not chosen to optimize detectability. However, it depends on the infrared cutoff and on the error model (Sec.~\ref{sec:robust}). Finding mode shapes optimized for this platform is the natural next step.
\end{enumerate}

\subsection{One-dimensional (quasi)condensate}
\label{sec:BEC1D}

The elongated (quasi)condensates of Ref.~\cite{Tajik:2022ycs} are a particularly attractive platform, since the tomographic reconstruction of the phononic covariance matrix has already been demonstrated in experiments~\cite{Gluza:2019rgx}, and localized modes share more entanglement in lower spatial dimensions~\cite{Agullo:2023fnp}. The parameters of that experiment give $\xi=0.253\,\mu$m, $\cs=2.05$~mm/s and $L_{\rm sys}=49\,\mu$m, with an imaging resolution of $\simeq3\,\mu$m $\approx12\xi$. Since this is larger than $5\xi$, the resolution sets the mode size, $R=12\xi$, for which $T_R=5.2$~nK. The modes are $N$ contiguous intervals of length $R$, each with the smearing function~\eqref{eq:f_ball} with $\delta=1$ and radius $R/2$ centered on the interval, assigned alternately to subsystems $A$ and $B$ (Fig.~\ref{fig:2d-geometry}b). Up to $N=16$ modes fit, leaving $0.2\,\mu$m, about one healing length, at each end, where the density is not homogeneous. The experimental temperature is $T_{\rm exp}=14$~nK ($13$--$16$~nK at $95\%$ confidence)~\cite{Tajik:2022ycs}, and we compute the LN in the thermal state. In this experiment the field is the relative phase between two condensates, and its zero mode, associated with the imbalance of atoms between them, is thermally populated (Sec.~\ref{sec:robust}). We include this population, through Eq.~\eqref{eq:ZeroModeTerm}, in all the results below.

Figures~\ref{fig:noisefree}b and~\ref{fig:bands}b show the LN of the noise-free state and the outcome of the error propagation, with the noise model of Appendix~\ref{subsubsec:detectability_frontier} and $\epsilon_{\rm r}=0.1$, Figure~\ref{fig:frontier}b shows the critical and detection temperatures as functions of the number of modes, and Table~\ref{tab:summary} lists the two temperatures. For $\epsilon_{\rm r}=0.2$, fewer than $30\%$ of the reconstructions within our error model are physical at $T_{3\sigma}$ for $N\geq5$, and the bands are not reliable there. The main messages are the following:

\begin{enumerate}
    \item As in two dimensions, the LN at low temperature grows with the number of modes. However, $T_{\rm c}$ and $T_{3\sigma}$ saturate due to the thermal noise added by fluctuations of the zero mode. We find that $T_{\rm c}$ saturates at about $5.4$~nK, {close to $T_R=5.2$~nK}, and for sixteen modes $T_{3\sigma}=4.8$~nK.
    \item At the present resolution, temperature is again the limiting factor: $T_{\rm exp}$ is $2.6$ times $T_{\rm c}$ of the largest configuration, and $2.9$ times its $T_{3\sigma}$.
    \item Precision plays a minor role. For sixteen modes $T_{3\sigma}$ lies $0.6$~nK below $T_{\rm c}$, so a better reconstruction gains little, and adding modes does not raise $T_{\rm c}$. What is needed is a temperature below $T_{\rm c}$.
    \item The imaging resolution remains the most effective lever, since it raises $T_R$ and with it the saturated $T_{\rm c}$. Modes of size $5\xi\simeq1.3\,\mu$m, comparable to the resolution of the two-dimensional experiments, have $T_R=12.4$~nK. $T_{\rm c}$ saturates at $\simeq12.6$~nK, and $T_{3\sigma}$ does so at $\simeq12.0$~nK. Both lie only $10$--$15\%$ below $T_{\rm exp}$, and for modes whose shape has not been optimized. 
    \item If the imbalance were fixed in each realization, the zero mode would carry no thermal population and $T_{\rm c}$ would keep growing with $N$. It would reach $10.0$~nK for sixteen modes of size $12\xi$ and $19.4$~nK for $N=25$ modes of size $5\xi$, with $T_{3\sigma}$ reaching $8.6$ and $17.8$~nK respectively. Fixing the imbalance and improving imaging resolution would place this platform well within the $3\sigma$ detectability window.
\end{enumerate}

\subsection{Polariton fluid}
\label{sec:polaritons_results}

We finally consider a homogeneous polariton fluid with the parameters of the samples of Ref.~\cite{Claude2023}. These give $\xi\simeq2.35\,\mu$m and $\cs\simeq0.58\,\mu$m/ps, and a homogeneous region of diameter $100\,\mu$m (in polaritons this region can be enlarged in a straightforward way by opening the waist of the pump beam). The fluid is at the sonic point, as demonstrated by spectroscopy~\cite{Claude2023}, so the excitations are massless; neglecting the excitonic reservoir, as we do in what follows, this corresponds to a pump detuning $\hbar\delta_p=gn_0$ (in the experiment the laser detuning, $\hbar\delta\simeq0.2$~meV, exceeds $gn_0$ at the turning point of the bistability by the energy shift due to the reservoir~\cite{Claude2023}). The acoustic field is in the steady state of Eq.~\eqref{eq:Spolaritons}~\cite{Busch:2013gna}, which is not thermal: there is no temperature to compare with, and the questions become which modes are entangled, and with what precision their entanglement can be detected.

Polaritons are expected to resolve the quadratures with better precision than BECs, thanks to well-developed quantum-optics tomographic tools~\cite{Karr2004SqueezingPolaritons,Bramati2007CorrelatedPolaritons,Boulier:2014us,2020FreqResolvedHomodyne,2021BalancedHomodinePolaritons,2023TimeResolvedHomodyne,Brune:2025wz}, and our reference here is $\epsilon_{\rm r}=0.05$. Since the global phase of a polariton fluid is fixed by the pump and is measured by homodyne detection, the variance of the global mode carries its own error, which we include with the same $\epsilon_{\rm r}$ (Appendix~\ref{subsubsec:detectability_frontier}). These errors refer to the intracavity state.

\begin{figure*}[t]
    \centering
    \includegraphics{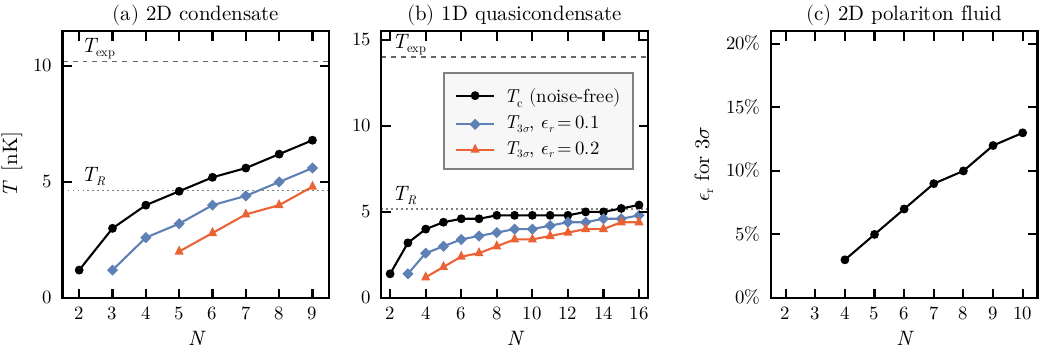}
    \caption{Detectability frontier {in the three platforms}. Critical temperature $T_{\rm c}$ of the noise-free state, and detection temperature $T_{3\sigma}$ for relative errors of $10\%$ and $20\%$, as functions of the number of modes $N$, for (a) the two-dimensional condensate of Ref.~\cite{Sparn2024PRL}, with a ball and shells of size $5\xi$ at the end of the cycle, and (b) the one-dimensional (quasi)condensate of Ref.~\cite{Tajik:2022ycs}, with intervals of length $12\xi$ and thermal population of the zero mode. Dashed line: experimental temperature $T_{\rm exp}$. Dotted line: $T_R$ defined in Eq.~\eqref{eq:Tscreening}. Where no point is shown, the entanglement is not detected at any $T\geq1$~nK. (c) Largest relative error $\epsilon_{\rm r}$ for which the LN of these configurations is detected at $3\sigma$, as a function of the number of modes $N$, for the polariton fluid of Ref.~\cite{Claude2023}, for a ball and $N-1$ shells of size $2\xi$. In (b), for $\epsilon_{\rm r}=0.2$ and $N\geq5$, fewer than $30\%$ of the reconstructions are physical at $T_{3\sigma}$.}
    \label{fig:frontier}\label{fig:pol_eps_required}
\end{figure*}

Figure~\ref{fig:noisefree}c shows the LN of the noise-free state as a function of the mode size, Fig.~\ref{fig:bands}c the outcome of the error propagation as a function of the number of shells, for $R=2\xi$ and $\epsilon_{\rm r}=0.05$, and Fig.~\ref{fig:frontier}c the largest error that still allows a $3\sigma$ detection. Table~\ref{tab:summary} summarizes the results. The main messages are the following:

\begin{enumerate}
    \item For the parameters reported in Ref.~\cite{Claude2023}, entanglement requires modes smaller than those used in condensates. For $R\geq2.64\xi$ it vanishes for every configuration that fits in the fluid.

    \item As in condensates, the number of modes is decisive. With $R=2\xi$, $E_{\mathcal N}>0$ from $N=3$ modes, and it grows almost linearly with the number of modes (dashed curve of Fig.~\ref{fig:bands}c). Adding shells never decreases the LN.
    
    \item Here precision is the potential limiting factor. With $\epsilon_{\rm r}=0.05$ the entanglement is detected at $3\sigma$ for $N\geq5$ modes (Fig.~\ref{fig:bands}c). Conversely, the largest error that still allows a $3\sigma$ detection with $N=10$ (as many modes as fit the fluid) reaches $13\%$ (Fig.~\ref{fig:frontier}c), so errors of about $10\%$ in the reconstructed second moments suffice for the largest configurations.
    \item For the parameters of Ref.~\cite{Claude2023}, the acoustic field does not have any relativistic regime. Polariton fluids are the platform where the superior tomography and the tunability of mass and geometry~\cite{Falque:2023ctx} can be exploited to explore field entanglement in open (non-relativistic) quantum fields, once appropriate modes have been selected. In this regime the modes of size $2\xi$ probe the entanglement of the non-thermal steady state.
\end{enumerate}

\begin{table*}[t]
\setlength{\tabcolsep}{3pt}
\resizebox{\textwidth}{!}{
\begin{tabular}{lccccl cccc}
\hline\hline
Platform & $\xi$ & $\cs$ & $R$ & $T_R$ & Modes & $T_{\rm c}$ & \multicolumn{2}{c}{$T_{3\sigma}$ for $\epsilon_{\rm r}=$} & $T_{\rm exp}$ \\
 & & & & & & & $0.2$ & $0.1$ & \\
\hline
2D BEC~\cite{Viermann2022Nature,Sparn2024PRL} & $0.616\,\mu$m & $1.87$~mm/s & $5\xi$ & $4.6$ & $N=5$ & $4.6$ & $2.0$ & $3.2$ & $10.2$ \\
 & & & & & $N=9$ & $6.8$ & $4.8$ & $5.6$ & \\
1D BEC~\cite{Tajik:2022ycs} & $0.253\,\mu$m & $2.05$~mm/s & $12\xi$ & $5.2$ & $N=6$ & $4.6$ & $2.4$ & $3.4$ & $14$ \\
 & & & & & $N=16$ & $5.4$ & $4.4$ & $4.8$ & \\
 & & & $5\xi$ & {$12.4$} & $N=25$ & $12.6$ & $12.0$ & $12.0$ & \\
Polaritons~\cite{Claude2022,Claude2023} & $2.35\,\mu$m & $0.58\,\mu$m/ps & $2\xi$ & --- & $N\leq10$ & --- &  $\;\;3\sigma$ detection if & $\epsilon_{\rm r}\leq0.13$ & --- \\
\hline\hline
\end{tabular}}%
\caption{Parameters and results for the three platforms; temperatures in nK. $R$ is the size of the modes, $T_R$ the temperature scale of Eq.~\eqref{eq:Tscreening}, $T_{\rm c}$ the critical temperature of the noise-free state, and $T_{3\sigma}$ the detection temperature for relative errors of $20\%$ and $10\%$ in the Gaussian error model of Appendix~\ref{subsubsec:detectability_frontier}. 2D entries are for the state after applying the contraction--expansion cycle of duration $0.85$~ms (Appendix \ref{app:cycle}) to an initial thermal state, and 1D entries for the thermal state including the thermal population of the zero mode (Sec.~\ref{sec:robust}); for the 1D entries and for $N=5$ in 2D with $\epsilon_{\rm r}=0.2$, fewer than $30\%$ of the reconstructions are physical at $T_{3\sigma}$. For polariton fluids, whose driven--dissipative acoustic field has no temperature, the last columns give the largest relative error for which the LN is detected at $3\sigma$ (reached for $N=10$). $T_{\rm exp}$ is the lowest reported operating temperature of the corresponding platform.}
\label{tab:summary}
\end{table*}

\subsection{Robustness of the results}
\label{sec:robust}

The results above rest on several approximations and choices, whose effect we collect here.

\emph{Acoustic approximation.} Modes of size $5\xi$ are not entirely within the acoustic regime: $20$--$27\%$ of the integral area below $|\tilde f|^2$ in momentum space lies above $\tk_\xi$ ($0.9\%$ for intervals of $12\xi$). With the full Bogoliubov dispersion~\eqref{eq:BogoliubovDispersion}, the LN at $1$~nK increases by about $35\%$ for modes of size $5\xi$ and by $11\%$ for intervals of $12\xi$, and $T_{\rm c}$ rises by $0.4$--$1.0$~nK in two dimensions and by up to $1.2$~nK in one (Appendix~\ref{app:IRcutoff}). The dispersion of the fluid thus adds entanglement, and the acoustic description underestimates the LN.

\emph{Infrared cutoff and zero mode.} The finite size of the system enters through the cutoff of Eq.~\eqref{eq:IRCutoff}, which removes the thermal population of the longest wavelengths. $T_{\rm c}$ of configurations with many modes is sensitive to its value. The cutoff assumes that the zero mode of the field carries no thermal population. This is the case for the two-dimensional data of Ref.~\cite{Sparn2024PRL}: the atom number fluctuates from shot to shot, but their analysis rescales each shot to the mean atom number, which removes the uniform density fluctuation from the reconstructed correlations. In Ref.~\cite{Tajik:2022ycs} the zero mode is the imbalance of atoms between the two condensates, which is not constrained by the conservation of the total number and is thermally populated. $T_{\rm c}$ then saturates as the number of modes grows (Sec.~\ref{sec:BEC1D}). Before the measurement, the two condensates of Ref.~\cite{Tajik:2022ycs} are tunnel-coupled and the acoustic field is massive, but including the mass changes $T_{\rm c}$ by less than $0.2$~nK, since the mass only affects wavelengths longer than $2\pi\cs/\omega_M\simeq60\,\mu$m, with $\omega_M=2\pi\times34$~Hz~\cite{Tajik:2022ycs}, which exceed the length of the system.

\emph{Tomography cycle.}\label{sec:cycle} The cycle is part of the measurement, so it must not create the entanglement that it is meant to reveal. Its effect on the LN is moderate, with a sign that depends on the duration $\tau$ of each ramp of the cycle. For $\tau=0.85$~ms, the value used here, $T_{\rm c}$ and $T_{3\sigma}$ coincide with those of the thermal state within $0.3$~nK for $N\geq3$ (Appendix~\ref{app:cycle}).

\emph{Global mode.} In condensates, neither tomography protocol detects a uniform shift of the phase, so the variance of the global mode, the combination of the smeared fields that such a shift moves, is not measured (Appendix~\ref{subsubsec:detectability_frontier}). Adding a random uniform shift to the state changes only this variance; since the shift displaces each mode separately, the result is a classical mixture of local unitaries, which cannot increase the LN (Sec.~\ref{sec:GaussianLN}). The LN in the limit of infinite variance is therefore a lower bound, whatever the true value of this variance. We find this bound numerically, and observe that $T_{\rm c}$ decreases by at most $0.11$~nK for every configuration with three or more modes, in one and in two dimensions, which leaves the values of Table~\ref{tab:summary} unchanged at the $0.2$~nK resolution at which they are given.

\emph{Error model.} The detection temperatures depend on the assumed error model, which uses a single parameter $\epsilon_{\rm r}$, the relative uncertainty on the reconstructed second moments (Appendix~\ref{subsubsec:detectability_frontier}). We emphasize that, a precise quantitative statement for a given experiment requires its own detailed modeling and error analysis.

\subsection{A temperature-based screening criterion}
\label{sec:screening}

The temperature scale of Eq.~\eqref{eq:Tscreening} provides a simple screening criterion for any platform whose acoustic field is in a thermal state: such a platform is a good candidate if
\begin{equation}
    T_{\rm exp}\lesssim T_R
\end{equation}
for the smallest modes that it can access. In terms of correlations, $T_R$ is the temperature at which the thermal length of the phonons, $\hbar\cs/(k_BT)$, equals the size of the modes: at shorter distances the correlations of the field are essentially those of the vacuum, and at longer ones they are dominated by thermal fluctuations, which add noise but no entanglement (Sec.~\ref{sec:GaussianLN}). The criterion thus asks for modes no larger than the thermal length. Quantitatively, for configurations with many modes, we find $T_c\simeq(1$--$2)\,T_R$ in the platforms considered.

To understand this criterion in more detail, Consider smearing functions that depend on $R$ only through an overall normalization factor and through the ratio $\vec x/R$, $f_I(\vec x)=R^{-(D+1)/2}F_I(\vec x/R)$, as is the case for Eqs.~\eqref{eq:f_ball} and~\eqref{eq:f_shell}, where every length is a fixed multiple of $R$. For a massless field in a thermal state at temperature $T$ and in an infinite system, rescaling the momenta as $\mathbf{q}=R\vk$ in the Fourier integrals of the thermal two-point functions~\eqref{eq:ThermalCovariance} then shows that the LN depends on $T$, $R$ and $\cs$ only through $T/T_R$.

The ratio $\tau_c=T_{\rm c}/T_R$ is then a number fixed by the geometry (number and shape of the modes, and bipartition). For the geometries described above, and in an infinite system with no cutoff, this number varies from $\tau_c\simeq0.3$--$0.4$ for a single pair to $\tau_c\simeq1$ for many modes, saturating for large enough $N$. The saturation is due to the thermal fluctuations at wavelengths longer than the region covered by the modes, which roughly add the same noise to every mode. For configurations with many modes, we expect $\tau_c$ to remain of order one for any profiles whose only length scale is $R$, that is, profiles that do not oscillate within their support.

Finite-size effects and Bogoliubov dispersion break this simple scaling by introducing corrections parameterized by the ratios $R/R_{\rm sys}$ and $\xi/R$ respectively (Sec.~\ref{sec:robust}). The infrared cutoff with which we model finite-size effects removes the thermal population of wavelengths too long to fit in the system. For the configurations studied here, which occupy a sizable fraction of the system, the cutoff thus suppresses a large part of that noise and raises $\tau_c$ above its infinite-system value, to $\simeq1.5$--$2$ for the configurations with as many modes as fit in the system. With this cutoff, which assumes that the zero mode of the field is not thermally populated, as occurs for condensates of fixed particle number, $\tau_c$ does not saturate as $N$ increases for the system sizes considered. If the zero mode is thermally populated, as in the one-dimensional experiment of Sec.~\ref{sec:BEC1D}, its fluctuations restore this noise, and $\tau_c$ saturates again at $\tau_c\simeq1$, consistent with the screening criterion and the interpretation of $T_R$ discussed above.

\section{Discussion and outlook}
\label{sec:outlook}

This article explores a protocol to detect  entanglement between localized modes of relativistic and open quantum fields that can be implemented in atomic Bose--Einstein condensates as well as in quantum fluids of light. We have assessed the results of this protocol in three quantum-fluid platforms reported in recent experiments~\cite{Sparn2024PRL,Tajik:2022ycs,Claude2023}. The protocol reconstructs the covariance matrix of a finite set of localized modes of the acoustic field and extracts the logarithmic negativity between two groups of them. Its central freedom is the choice of modes, which can be made in the post-processing of the data. 

Three results stand out (Figs.~\ref{fig:bands} and ~\ref{fig:frontier} and Table~\ref{tab:summary}). First, subsystems made of several modes are key to detectability. Second, in condensates temperature is the limiting factor: current experiments operate at temperature higher than the critical  temperature above which the modes are not entangled for the mode configurations that we explored. Third, in the (non-thermal) steady state of a resonantly driven polariton fluid~\cite{Busch:2013gna}, and for the platform reported in~\cite{Claude2023}, its localized modes are entangled only if their support is below the size at which the excitations behave as a relativistic field. Within our noise model, their entanglement would be detectable if the relative errors in the reconstructed second moments were reduced below $13\%$.

These results indicate what a first detection requires in each platform. In the two-dimensional condensates of Refs.~\cite{Viermann2022Nature,Sparn2024PRL}, the distance to a detection is a factor of about two in temperature. It can be closed from both sides: by lowering the temperature of the gas, or by raising $T_{\rm c}$ and $T_{3\sigma}$, either with more modes, which requires a larger homogeneous region, or with modes optimized for the platform. In the one-dimensional (quasi)condensates of Ref.~\cite{Tajik:2022ycs}, where the tomographic reconstruction has already been demonstrated~\cite{Gluza:2019rgx}, the imaging resolution is the most effective  improvement, but it is not enough by itself. The thermal population of the zero mode makes $T_{\rm c}$ saturate as the number of modes grows. Modes of size $5\xi\simeq1.3\,\mu$m, which require a resolution comparable to that of the two-dimensional experiments, would raise $T_{\rm c}$ and $T_{3\sigma}$ to $12.6$ and $12.0$~nK, $10$--$15\%$ below the $14$~nK of the gas, even without optimizing their shape, so that a slightly lower temperature is needed as well. If the imbalance between the two condensates can be kept fixed, the zero mode would carry no thermal population, and both temperatures of the $5\xi$ modes would lie above the reported value. In polariton fluids, where the quantum field is open, the requirement is on the measurement rather than on the state: with the parameters of Ref.~\cite{Claude2023}, modes of size $2\xi$ are entangled, and detecting their entanglement at $3\sigma$ requires relative errors on the second moments of at most $13\%$ for the largest configuration that fits in the fluid.

Three ingredients of our estimates should be refined before a quantitative comparison with a specific experiment can be made. The first is the error model (see Appendix~\ref{subsubsec:detectability_frontier} for details). A single relative error, independent for each second moment, stands in for the error budget of a real reconstruction, in which the errors can be correlated and depend on the number of repetitions and on the details of each experiment. The detection temperatures inherit this simplification, whereas the critical temperatures do not depend on it.

The second is the finite size of the system, which we model with an infrared cutoff. The critical temperature of the largest configuration is sensitive to its value (Appendix~\ref{app:IRcutoff}), and a description with the boundary conditions of each trap should replace it. The third is the description of the fluid. In condensates, the acoustic approximation underestimates the entanglement of modes of size $5\xi$ (Sec.~\ref{sec:robust}); in polariton fluids, the steady state that we use does not include the excitonic reservoir or the phonons of the semiconductor lattice (Sec.~\ref{sec:polaritonprotocol}). None of this affects the protocol itself, which reconstructs the state of the modes from the data and assumes neither a temperature nor a model of the losses (Sec.~\ref{sec:protocol}).

Several extensions follow directly. The most immediate is the optimization of the modes. Partner modes~\cite{Hotta:2015yla,Trevison:2018ear,Hackl:2019hfl,Agullo:2025lug,Agullo:2025dxp} and negativity cores~\cite{Klco:2021cxq,Pye:2026siw,Pye:2026ehc} identify the degrees of freedom in which the entanglement is concentrated, and the task is to find modes that capture most of it within the constraints of each platform: the acoustic regime, the imaging resolution and the size of the fluid. Since the modes are defined by weights applied to pixel-resolved data, different choices can be compared on the same data set. The other predictions for localized modes reviewed in Sec.~\ref{sec:ModeChoice} can be tested along the same lines: the decay of the entanglement with the separation between the modes, its dependence on the number of spatial dimensions, for which one- and two-dimensional condensates can be compared, and its suppression by a mass, which in polariton fluids is controlled by the drive~\cite{Falque:2023ctx}. The acoustic regime is not a requirement of the protocol either: modes smaller than $5\xi$ are more entangled at a given temperature, and they probe the entanglement of the dispersive excitations of the fluid, which is no longer that of a relativistic field. In polariton fluids, a further step is to add to the description of the steady state the excitonic reservoir~\cite{Stepanov_2019_reservoir}, which modifies the spectrum of the excitations, and the phonons of the semiconductor lattice~\cite{frerot2024phonons}, which populate them thermally, and to determine how both change the entanglement between localized modes. Finally, the protocol is not restricted to homogeneous and stationary fluids. Inhomogeneous or time-dependent configurations simulate quantum fields on curved spacetimes, such as expanding universes~\cite{Eckel:2017uqx,Viermann2022Nature,Sparn2024PRL,Gondret2025arXiv}, black holes~\cite{Steinhauer:2015saa,MunozdeNova:2018fxv,Nguyen:2015ilv,Jacquet:2021scv}, ergoregions~\cite{Torres:2016iee,Svancara:2023yrf,Delhom:2023gni,Guerrero:2025kdn,SRPolaritons}, or black-white hole pairs~\cite{Steinhauer:2014dra}, and the same steps give access to the entanglement between localized modes in them, which is predicted to depend on the curvature (Sec.~\ref{sec:ModeChoice}). This would complement the observations of the correlations between the quasiparticles created in these configurations~\cite{Jaskula:2012ab,Hung:2012nc,Steinhauer:2015saa,MunozdeNova:2018fxv,Chen:2021xhd,Gondret2025arXiv}.

The entanglement that the vacuum of a quantum field distributes among its localized modes has not been observed yet. Our estimates, obtained with modes that are not optimized, place current condensate experiments within a factor of two to three in temperature of the regime in which it can be detected, and they identify the improvements in temperature, imaging resolution and precision that would close this gap.\\


\section{Acknowledgements}
We thank Alberto Bramati, Eduardo Mart\'in-Mart\'inez, Elinor Kath, Killian Guerrero, Markus Oberthaler, Maxime Jacquet,  Stefano Liberati, Tales Rick Perche, and Vincent Vennin for helpful comments and discussions during the elaboration of this work. AD acknowledges funding from the European Union’s Horizon Europe research and innovation programme under the Marie Skłodowska-Curie grant agreement No. 101207162 (QuESHeFol). IA has been supported in part by the NSF grants PHY-2409402 and by the Hearne Institute of theoretical physics at Louisiana State University, the COST Action CA23115 and \href{https://withoutspacetime.org}{WOST, WithOut SpaceTime project}, led by the Center for Spacetime and the Quantum (CSTQ), and supported by Grant ID\# 63683 from the John Templeton Foundation.~The opinions expressed in this project/publication are those of the author(s) and do not necessarily reflect the views of the John Templeton Foundation.~I.A.~has benefited from the visiting fellow program of Perimeter Institute for Theoretical Physics.~Research at Perimeter Institute is supported
by the Government of Canada through the Department of Innovation, Science, and Economic
Development, and by the Province of Ontario through the Ministry of Colleges and Universities.  APL acknowledges support from the Ramón Areces Foundation through its postdoctoral fellowships. PRM acknowledges support from the Royal Commission for the Exhibition of 1851 through its postdoctoral fellowships. The Viking cluster was used during this project, which is a high performance compute facility provided by the University of York. We are grateful for computational support from the University of York, IT Services, and the Research IT team. During the preparation of this work the authors used Claude (Anthropic) and ChatGPT (OpenAI) to assist with language editing, consistency checks of the manuscript, and figure generation. All AI-assisted output was reviewed, verified and edited by the authors, who take full responsibility for the content of this article.

\bibliography{Refs.bib}

\appendix

\section{Error propagation and detectability frontier}
\label{subsubsec:detectability_frontier}\label{app:ErrorModel}

In the absence of measurement noise, the entanglement between the chosen modes survives up to a critical temperature (Sec.~\ref{sec:results}). Realistic experimental conditions introduce statistical noise that can obscure the signal, and to estimate the feasibility of a detection one must propagate the uncertainties of the reconstructed covariance matrix to the LN. {This appendix describes the error model of Sec.~\ref{sec:merit}, its propagation to the LN, and its limitations.}

{\emph{Error model.} In all three platforms the covariance matrix is reconstructed indirectly (Sec.~\ref{sec:protocol}), so that the statistical errors of its elements are correlated. We do not model these correlations, and we use a single parameter, the relative error $\epsilon_{\rm r}$ of each second moment. The modes, the bipartition and the LN are always those of Sec.~\ref{sec:modes}. The only choice that the error model makes is the set of linear combinations of these modes whose second moments receive independent errors. In condensates neither tomography protocol is sensitive to a uniform shift of the field, $\hat\phi\to\hat\phi+c$, which shifts each smeared field by $c$ times the integral of its smearing function, $\hat\Phi_I\to\hat\Phi_I+c\,v_I$ with $v_I=\int\dif^D\vx\,f_I$. To place the errors, we therefore rewrite the field--field entries in terms of the $N-1$ relative fields $\hat\Phi_I/v_I-\hat\Phi_{I+1}/v_{I+1}$, which do not change under the shift, and one global mode $\sum_I v_I\hat\Phi_I/\sum_I v_I^2$, which shifts by $c$; the momenta are left unchanged. These are the relational fields of Ref.~\cite{Agullo:2026jfu}, up to normalization. Writing $\bm\sigma'$ for the covariance matrix in terms of these modes, every second moment $\sigma'_{ij}$ receives an independent Gaussian error with standard deviation $\epsilon_{\rm r}|\sigma'_{ij}|$. Since the global mode is not measured in condensates, we leave its variance unperturbed. In polariton fluids it is measured against the pump, and its variance receives an error of the same relative size (Sec.~\ref{sec:polaritons_results}).}

{Since the change of variables is linear and invertible, each perturbed $\bm\sigma'$ is transformed back into a covariance matrix of the modes of Sec.~\ref{sec:modes}, and the LN between $A$ and $B$ is computed from it. This set of modes has a second advantage. Fluctuations of the field with wavelength much longer than the region covered by the modes act on them as a uniform shift, so that the thermal part of the field--field correlators, which grows as $\tk_{\rm IR}\to0$ in one and two dimensions (Appendix~\ref{app:IRcutoff}), enters only the variance of the global mode. The second moments of the relative fields, whose smearing functions integrate to zero, converge. Errors proportional to the raw field--field entries, which all contain this large variance, would instead not converge as $\tk_{\rm IR}\to0$, even where the noise-free LN does.}

\begin{figure*}[t]
    \centering
    \includegraphics{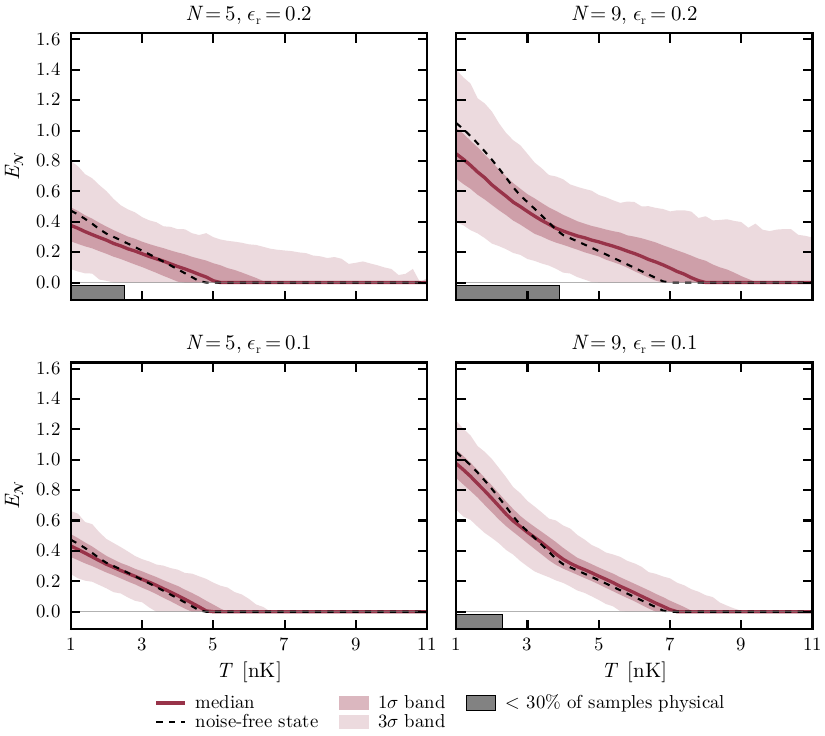}
    \caption{Two-dimensional condensate of Sec.~\ref{sec:BEC2D}, state at the end of the cycle: logarithmic negativity as a function of temperature for $N=5$ (left) and $N=9$ (right), with the MC error propagation for $\epsilon_{\rm r}=0.2$ (top) and $\epsilon_{\rm r}=0.1$ (bottom). The solid line is the median of the reconstructed LN, and the shaded regions are the $68.3\%$ ($1\sigma$) and $99.7\%$ ($3\sigma$) bands. Dashed: noise-free value. Gray bar: temperatures at which fewer than $30\%$ of the MC samples are physical. The accepted samples are biased towards more mixed states, so that in this regime the bands lie below the noise-free LN.}
    \label{fig:LNvsT2DCycle}
\end{figure*}

\begin{figure*}[t]
    \centering
    \includegraphics{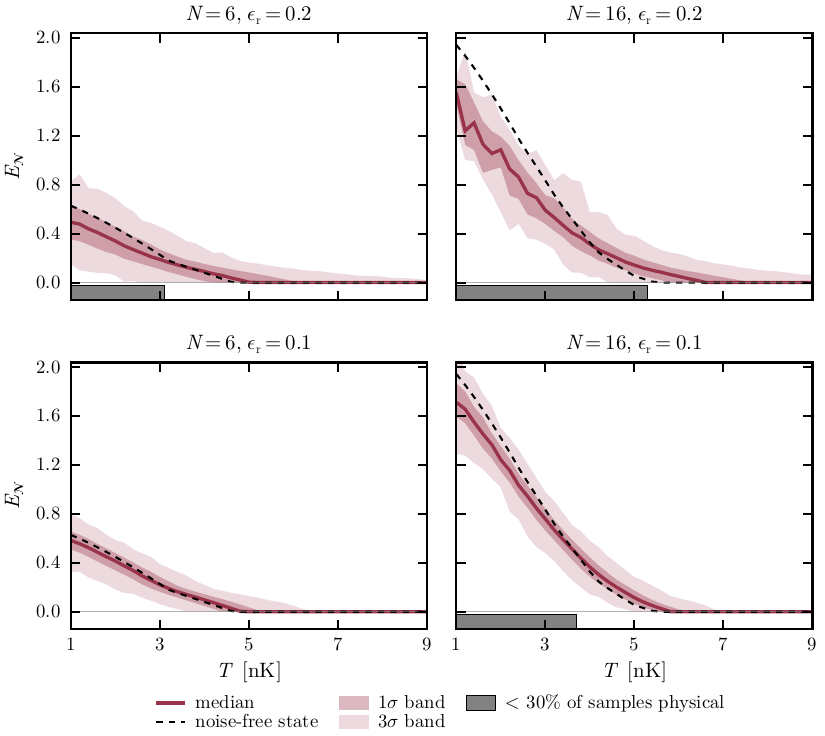}
    \caption{One-dimensional (quasi)condensate of Sec.~\ref{sec:BEC1D}: MC propagation of a relative error $\epsilon_{\rm r}=0.2$ (top) and $\epsilon_{\rm r}=0.1$ (bottom) on the second moments for the configuration of Fig.~\ref{fig:noisefree}b with $N=6$ (left) and $N=16$ (right){, including the thermal population of the zero mode}: median (solid),  noise-free value (dashed), and $68.3\%$ and $99.7\%$ bands. Gray bar: temperatures at which fewer than $30\%$ of the MC samples are physical; there the bands lie below the noise-free LN.}
    \label{fig:1D_12xi}
\end{figure*}

\begin{figure*}[t!]
    \centering
    \includegraphics{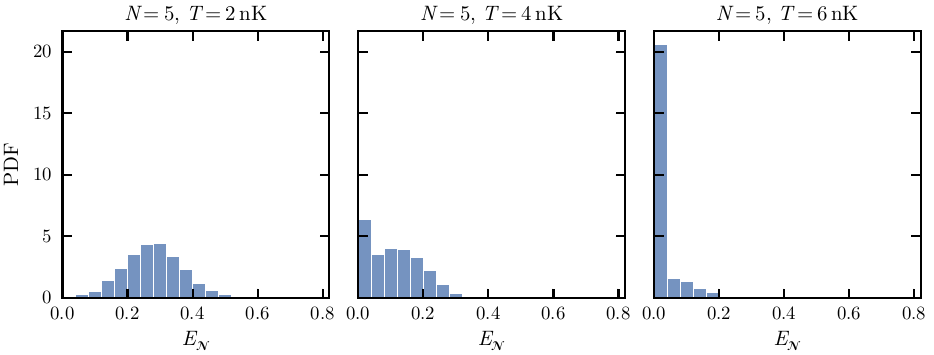}
     \caption{Probability distributions of the LN obtained from the Monte Carlo sampling for $N=5$ and three temperatures, with $\epsilon_{\rm r}=0.2$; at $T=2$~nK fewer than $30\%$ of the samples are physical (Fig.~\ref{fig:LNvsT2DCycle}). The hard boundary at $E_{\mathcal N}=0$ and the skewness of the distributions are clearly visible, illustrating why linear error propagation fails.}
    \label{fig:Hist2DCycle}
\end{figure*}

{\emph{Propagation to the LN.} Linear error propagation is inadequate here, because the LN is a highly non-linear function of the covariance matrix, and Gaussian propagation ignores the boundaries of the physical parameter space and predicts negative values of the LN or covariance matrices that violate the uncertainty principle. We therefore sample the perturbed matrices by Monte Carlo and discard the unphysical ones, as described in Sec.~\ref{sec:merit}. The resulting distributions of $E_{\mathcal N}$ are skewed and bounded at $E_{\mathcal N}=0$ (Fig.~\ref{fig:Hist2DCycle}). The mean is then a biased estimator, especially at high temperature, where the samples accumulate at $E_{\mathcal N}=0$, and we use the median instead. Figures~\ref{fig:LNvsT2DCycle} and~\ref{fig:1D_12xi} complement Fig.~\ref{fig:bands} with $N=5$ and $9$ in two dimensions and $N=6$ and $16$ in one dimension, with thermal population of the zero mode, for $\epsilon_{\rm r}=0.2$ (top panels) and $0.1$ (bottom panels).}

{\emph{Detection temperature.} We evaluate $P(E_{\mathcal N}>0)$ on a grid of temperatures in steps of $0.2$~nK, and $T_{3\sigma}$ (Sec.~\ref{sec:merit}) is the highest temperature of the grid with $P(E_{\mathcal N}>0)\geq99.865\%$. Likewise, $T_{\rm c}$ is the highest temperature of the grid with $E_{\mathcal N}>0$ in the noise-free state. In polariton fluids the same criterion gives the largest $\epsilon_{\rm r}$ that allows a detection (Fig.~\ref{fig:frontier}c). Above $T_{\rm c}$ the noise alone gives $E_{\mathcal N}>0$ in up to $\simeq98\%$ of the samples at $\epsilon_{\rm r}=0.2$, so that only the lower edge of the band is meaningful for detection.}

\emph{Rejected samples.} At the lowest temperatures, where the states are nearly pure, a large fraction of the samples is rejected: at $\epsilon_{\rm r}=0.2$ fewer than $30\%$ pass below $2.4$--$5.2$~nK (shaded in Figs.~\ref{fig:LNvsT2DCycle} and~\ref{fig:1D_12xi}), and at $\epsilon_{\rm r}=0.1$ below $2.2$--$3.6$~nK. Rejection removes the least mixed samples, so that there the median lies $20$--$25\%$ below the theoretical LN at $\epsilon_{\rm r}=0.2$ and the bands lie below it. For the same reason the $3\sigma$ frontiers, at which $9$--$58\%$ of the samples are accepted at $\epsilon_{\rm r}=0.2$ and $74$--$100\%$ at $\epsilon_{\rm r}=0.1$, are lowered by the rejection.

{\emph{Limitations.} First, $\epsilon_{\rm r}$ refers to the second moments of the relative fields, and it should not be identified directly with the precision quoted for a specific experiment. Second, the error is taken proportional to each second moment, whereas in a reconstruction from $M$ repetitions the statistical error of a correlator is set by the variances of the two modes involved, $\sim[(\sigma_{II}\sigma_{JJ}+\sigma_{IJ}^2)/M]^{1/2}$, so that small correlators between distant modes receive less noise in our model than in a shot-noise model. Third, the results depend on the set of modes in which the errors are independent. As a check we have repeated the analysis with independent errors of relative size $\epsilon_{\rm r}$ on the raw entries $\sigma_{ij}$ (results not shown). These errors frequently produce unphysical matrices, and the accepted samples are biased towards lower negativity, so that this model yields lower frontiers. Matching the $3\sigma$ frontiers of the two models, $\epsilon_{\rm r}=0.1$ for the relative fields corresponds to independent errors of about $1\%$ on the raw entries in two dimensions and about $0.5\%$ in one.}

{\emph{Relation to the precision in momentum space.} In the two-dimensional experiments the state is reconstructed in momentum space, from the offset $B_\tk$ and the amplitude $A_\tk$ of the spectrum~\eqref{eq:spectrum}, with a relative precision of about $5\%$ (Appendix~\ref{app:cycle}). We have repeated the analysis for every configuration of Fig.~\ref{fig:frontier}a with Gaussian errors of this size on $B_\tk$ and $A_\tk$ at the end of the cycle, in two limiting cases. If the errors are independent in each interval of $\tk$ of width $\pi/R_{\rm sys}$, each localized mode averages over about ten of them, and its second moments inherit errors of $1$--$2\%$; for $N=9$, $T_{3\sigma}=6.0$~nK. If instead the errors are common to all momenta, as for a miscalibration of the overall scale of the spectra, $T_{3\sigma}=5.0$~nK for $N=9$. For $N=3$--$9$, $T_{3\sigma}$ for $\epsilon_{\rm r}=0.1$ lies between the two cases, and for $\epsilon_{\rm r}=0.2$ it lies below ---hence this case is slightly conservative in this sense.}

{\emph{Variance of the global mode.} This variance is not measured in condensates (Sec.~\ref{sec:robust}). In one dimension it has a negligible effect on the negativity, since $E_{\mathcal N}$ changes by less than $4\%$ when it is increased by up to three orders of magnitude. In two dimensions, increasing it lowers $E_{\mathcal N}$, by $0.4\%$ at $1$~nK and $6\%$ at $6.4$~nK for $N=9$, and by $2\%$ at $1$~nK and up to $60\%$ close to $T_{\rm c}$ for $N=5$, and the reduction saturates beyond a factor of ten increase. The limit of large variance gives the lower bound of Sec.~\ref{sec:robust}. In this limit a single ball--shell pair is no longer entangled, while $T_{\rm c}$ of the configurations with $N\geq3$ decreases by at most $0.11$~nK.}

\begin{figure*}[t]
    \centering
    \includegraphics{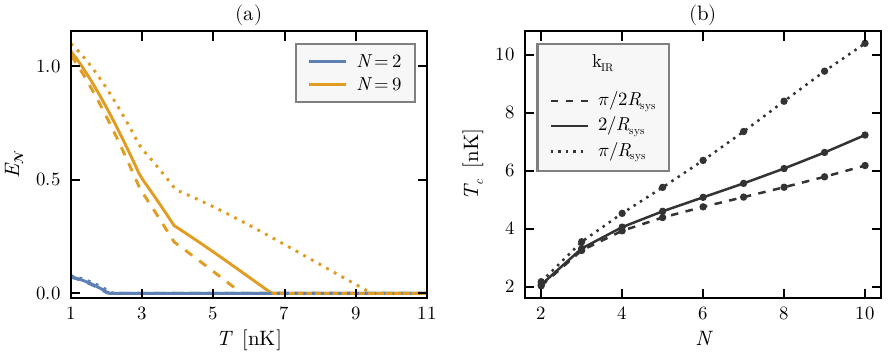}
    \caption{Two-dimensional condensate of Sec.~\ref{sec:BEC2D} in the stationary thermal state, for three values of the infrared cutoff of the thermal integrals: $\tk_{\rm IR}=\pi/2R_{\rm sys}$ (dashed), $2/R_{\rm sys}$ (solid, used in the main text) and $\pi/R_{\rm sys}$ (dotted). (a) LN between the alternating subsystems of a ball and one and eight shells ($N=2$ and $9$) of size $5\xi$ as a function of temperature. (b) Critical temperature of the ball and $N-1$ shells of size $5\xi$ as a function of $N$.}
    \label{fig:LN_vs_T_2D}
\end{figure*}


\section{Infrared cutoff and acoustic approximation}
\label{app:IRcutoff}

{\textit{Thermal and vacuum parts, and the zero mode.} The vacuum part of the two-point functions is integrated down to $\tk\xi=10^{-6}$, as removing a region of momentum space from it yields covariance matrices that violate the uncertainty principle. In one dimension this integral diverges logarithmically as its lower limit goes to zero, but the divergence only enters the variance of the global mode, i.e.\ of a uniform shift of $\hat\phi$, and the LN does not change significantly when the limit is lowered further (Appendix~\ref{subsubsec:detectability_frontier}). In the field--field correlators the thermal integrand grows as $T/\tk^2$ for $\tk\to0$, and the cutoff is needed for the integral to converge in one and two dimensions. In the momentum--momentum correlators it tends to a constant proportional to $T$, and the integral converges without it; there, removing the region $\tk<\tk_{\rm IR}$ amounts to an assumption on the zero mode. In a finite system the zero mode is a free particle, and the distribution of its conserved momentum $\hat\pi_0$ is set by the preparation of the system. The cutoff corresponds to assuming $\langle\{\hat\pi_0,\hat\pi_0\}\rangle=0$, as is the case at fixed atom number. If instead the zero mode is thermally populated, $\langle\{\hat\pi_0,\hat\pi_0\}\rangle=2T$. Each smeared momentum overlaps with the zero mode through $\int\dif^D\vx\,g_I/\sqrt{V_{\rm sys}}$, so the momentum--momentum correlators of Eq.~\eqref{eq:ThermalCovariance} receive the additional term
\begin{equation}
    \frac{2T}{V_{\rm sys}}\int\dif^D\vx\,g_I(\vx)\int\dif^D\vx'\,g_J(\vx')\,,
    \label{eq:ZeroModeTerm}
\end{equation}
which has the same sign for every pair of modes, since our smearing functions are positive. It adds classical correlations between all the modes and lowers the LN. The zero mode is thermally populated in the one-dimensional platform of Sec.~\ref{sec:BEC1D}.}

\textit{Infrared cutoff.} Figure~\ref{fig:LN_vs_T_2D} shows the LN as a function of temperature for the ball--shell configuration of Fig.~\ref{fig:2d-geometry}a, with one and eight shells ($N=2$ and $9$) of size $5\xi$, and three values of the infrared cutoff, $\tk_{\rm IR}=\pi/2R_{\rm sys}$, $2/R_{\rm sys}$ (Eq.~\eqref{eq:IRCutoff}, used in the main text) and $\pi/R_{\rm sys}$. Increasing the cutoff enhances the LN, since thermal noise predominantly affects long-wavelength modes. At small wavenumbers, the thermal occupation number grows as $n_T(\omega_\tk)\simeq T/\omega_\tk\propto|\vk|^{-1}$, and the thermal part of the field--field correlator as $|\vk|^{-2}$, which makes the correlations sensitive to the cutoff. For a single shell the effect of the cutoff is small ($T_{\rm c}$ changes by at most $0.2$~nK), but it grows with the number of shells (Fig.~\ref{fig:LN_vs_T_2D}b). For $N=9$ the stationary $T_{\rm c}$ is $5.8$, $6.6$ and $9.5$~nK for the three cutoffs. { The preliminary computations with Neumann boundary conditions at fixed atom number mentioned in Sec.~\ref{sec:QFTinFluids} give the same $T_{\rm c}$ for $N=3$--$5$ and higher values for larger $N$ ($8.6$~nK for $N=9$), so that $2/R_{\rm sys}$ is conservative with respect to them.}
 
\textit{Acoustic approximation.}
The choice $R\gtrsim5\xi$ for the radius of the ball and the width of the shells keeps most of the support of the modes below $\tk_\xi$, but not all of it: for $R=5\xi$, $20\%$ of $\int|\tilde f|^2$ lies above $\tk_\xi$ for the ball and $22$--$27\%$ for the shells in two dimensions, and $27\%$ for intervals of $5\xi$ in one dimension ($0.9\%$ for intervals of $12\xi$) (see Sec.~\mbox{\ref{sec:QFTinFluids}} for details). If we instead take the acoustic region to be $\tk\xi\leq1$, the less conservative definition of Sec.~\ref{sec:QFTinFluids}, the numbers drop to $1\%$ for the $5\xi$ ball and at most $10\%$ for the $5\xi$ shells in 2D, and $8\%$ for the $5\xi$ intervals in 1D ($0.4\%$ for intervals of $12\xi$).

To quantify the effect, we have recomputed the stationary covariance matrices with the full Bogoliubov dispersion~\eqref{eq:BogoliubovDispersion}. The dispersion changes the weights of the phase and density fluctuations and not only the frequency: in Eq.~\eqref{eq:ThermalCovariance} the factor $1/\omega_\tk$ of the field block becomes $\omega_\tk/\cs^2\tk^2$, and the factor $\omega_\tk$ of the momentum block becomes $\cs^2\tk^2/\omega_\tk$, with $\omega_\tk$ given by Eq.~\eqref{eq:BogoliubovDispersion}. The LN at $1$~nK increases by about $35\%$ for the modes of size $5\xi$, in two and in one dimension, and by $11\%$ for the intervals of $12\xi$. The critical temperature of the stationary state rises by $0.4$--$1.0$~nK in two dimensions (from $4.6$ to $5.1$~nK for $N=5$ and from $6.6$ to $7.5$~nK for $N=9$), by $0.2$~nK for the intervals of $12\xi$ and by $1.0$--$1.2$~nK for those of $5\xi${, with thermal population of the zero mode}. The dispersion of the fluid thus adds entanglement, and the results of the acoustic description reported in Sec.~\ref{sec:results} are conservative.

\section{Tomography from density and dynamics and the contraction--expansion cycle}
\label{app:cycle}

\textit{Tomography from density and dynamics.} 
It is convenient to set up the implementation of dynamics in Fourier space, since homogeneity and isotropy of the fluid imply that the dynamics only couples $\vk$ with $-\vk$. The density-contrast correlations at time $t$ are then encoded in the spectrum $S_\tk(t)$, the Fourier transform of the density-contrast correlation function, which by isotropy depends only on $\tk=|\vk|$, and during free evolution the spectrum of each pair takes the form
\begin{equation}
    S_\tk(t)=B_\tk+A_\tk\cos\left[2\omega_\tk(t-t_{\rm off})+\theta_\tk\right],
    \label{eq:spectrum}
\end{equation}
with $A_\tk\geq0$ and $B_\tk\geq1/2$. The offset $B_\tk$, the amplitude $A_\tk$ and the phase $\theta_\tk$ are directly extracted from the data, and they fix the covariance matrix of the pair $(\vk,-\vk)$ at any time $t\geq t_{\rm off}$~\cite{Viermann2022Nature,Agullo:2024lry}. The covariance matrix of the localized modes can then be computed through the Fourier weights of Sec.~\ref{sec:pedagogical}, as in Eqs.~\eqref{eq:squeezed_thermal_state} below. Since each image is destructive, every time in the series requires its own set of repetitions, and $\bm\sigma$ is reconstructed statistically, by computing the expectation values via averaging over identical realizations.

In a stationary state the spectrum does not oscillate, $A_\tk=0$, and $B_\tk$ alone fixes the state. We therefore use dynamics to prepare a controlled non-stationary state. This dynamics is imprinted by tuning the scattering length with an external magnetic field close to a Feshbach resonance~\cite{Chin2010}, as in Refs.~\cite{Viermann2022Nature,Sparn2024PRL}. The cycle maps the thermal state into a two-mode squeezed thermal state of each pair $(\vk,-\vk)$, with Bogoliubov coefficients $(\alpha_\tk,\beta_\tk)$ computed from the time dependence of the speed of sound, for which $A_\tk=(1+2n_T)|\alpha_\tk\beta_\tk|$, $B_\tk=(1+2n_T)(1/2+|\beta_\tk|^2)$ and $\theta_\tk={\rm Arg}(\alpha_\tk\beta_\tk)$~\cite{Agullo:2024lry}. This is precisely the information extracted in Ref.~\cite{Viermann2022Nature} after an expansion ramp, so the reconstruction uses techniques that are already in place.

Two remarks are in order. First, the state reconstructed in this way is the state of the phonons at the end of the cycle, and it is for this state that the predictions of Sec.~\ref{sec:results} are made. We choose the cycle of a small enough amplitude to create a negligible number of phonons ($|\beta_\tk|^2<10^{-2}$ at all $\tk$), and we show at the end of this appendix that its effect on the LN is moderate, with a sign that depends on the duration of the cycle.
 Second, there is a trade-off: the information on the phase block enters through the amplitude $A_\tk\propto|\alpha_\tk\beta_\tk|$, so a perfectly adiabatic cycle would carry none. The cycle used in Sec.~\ref{sec:results} is a compromise between the two requirements, and the error model of Appendix~\ref{subsubsec:detectability_frontier}, which assigns the same relative error to all two-point functions, should be read with this in mind. 

\begin{figure}[t]
    \centering
    \includegraphics{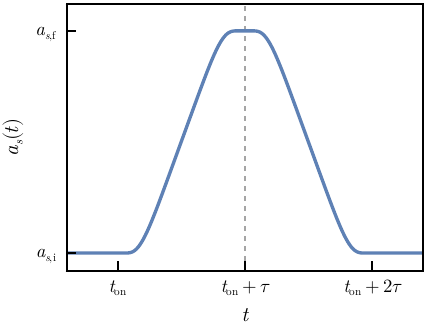}
    \caption{Time dependence of the scattering length during the smooth contraction--expansion cycle implemented in the condensate.}
    \label{fig:ScatteringLength}
\end{figure}

The relative precision on $A_\tk$ and $B_\tk$ achieved in Refs.~\cite{Viermann2022Nature,Sparn2024PRL,PrivComm} is about $5\%$. Closely related reconstructions have been carried out in the 2D experiment~\cite{Chen:2021xhd}, where density correlations after an interaction quench have certified entanglement between quasiparticles of opposite momenta. The protocol applies to these platforms directly, with the imprinted dynamics playing the role of the quench.

\textit{The contraction--expansion cycle.}
As explained in Sec.~\ref{sec:BECprotocol}, the tomography requires a non-stationary state, which we prepare with a smooth cycle of the scattering length, i.e.\ of the speed of sound, $\cs\propto\sqrt{a_s}$. Following~\cite{Agullo:2024lry}, we take
\begin{equation}
\begin{split}
a_s (t) &= a_{s, \text{i}} + \left(a_{s,\text{f}} - a_{s,\text{i}}\right)\\
&\times\big[\Theta_{\tau}(t - t_{\text{on}} - \tau/2) - \Theta_{\tau}(t - t_{\text{off}} + \tau/2)\big],
\label{eq:CycleScatteringLength}
\end{split}
\end{equation}
where $\Theta_{\tau}(t) = \Big[1 + \tanh\big(\cot[\pi(\frac{1}{2} - \frac{t}{\tau})]\big)\Big]/2$, illustrated in Fig.~\ref{fig:ScatteringLength}. Here, $t_{\text{off}} = t_{\text{on}} + 2\tau$, and $\tau$ controls the steepness of the cusp. We take $a_{s,{\rm i}}=$ $200$$\,a_0$ and $a_{s,{\rm f}}=$ $250$$\,a_0$, i.e.\ a contraction of the healing length from $\xi=$ $0.616$$\,\mu$m to $\xi_c=$ $0.551$$\,\mu$m, with the speed of sound increasing from $1.87$ to $2.09$~mm/s, followed by the return to the initial values: in the analogue-gravity language, a contraction--expansion cycle of the effective spacetime. The cycle lasts $2\tau=1.7$~ms ($\tau=0.85$~ms). For modes of size $5\xi$, $k\sim1/(5\xi)$, it creates $|\beta_k|^2\simeq4\times10^{-3}$ quanta, and $|\beta_k|^2<10^{-2}$ at all $k$, far below the thermal occupation at the relevant temperatures ($n_T\simeq0.7$ at $k\xi=0.2$ and $T=5$~nK). The effect of the cycle on the LN discussed below comes instead from the interference term $\propto\alpha_k\beta_k$, which is first order in $|\beta_k|\simeq0.06$. 

\begin{figure*}[tb]
    \centering
    \includegraphics{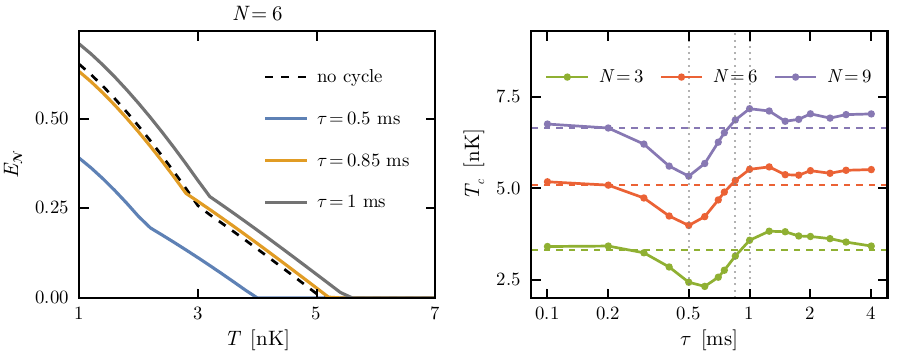}
    \caption{Effect of the contraction--expansion cycle of Eq.~\eqref{eq:CycleScatteringLength} on the LN between the alternating subsystems of Fig.~\ref{fig:concentric_disks}, in the two-dimensional condensate of Sec.~\ref{sec:BEC2D} ($R=5\xi$, shells of width $5\xi$, state at the end of the cycle). Left: LN as a function of temperature for $N=6$ in a stationary thermal state (dashed) and after cycles with $\tau=0.5$, $0.85$ (used in Sec.~\ref{sec:results}), and $1$~ms. Right: critical temperature as a function of $\tau$ for $N=3$, $6$ and $9$; dashed lines: stationary state. Dotted vertical lines: $\tau=0.5$, $0.85$, and $1$~ms.}
    \label{fig:LN_2DBEC_contraction-expansion}
\end{figure*}

The state at the end of the cycle is a two-mode squeezed thermal state between $\vk$ and $-\vk$. To compute the correlations of the smeared operators in it, we use the two bases of creation and annihilation operators $\hat{\bm B}_{\vec k}:= (\hat b_{\vec k} \quad \hat b_{\vec k}^\dagger \quad \hat b_{-\vec k} \quad \hat b_{-\vec k}^\dagger)^\top$ and $\hat{\bm A}_{\vec k}:= (\hat a_{\vec k} \quad \hat a_{\vec k}^\dagger \quad \hat a_{-\vec k} \quad \hat a_{-\vec k}^\dagger)^\top$, related by the Bogoliubov transformation $\hat {\bm B}_{\vec k} = {\bm S}_k \cdot \hat {\bm A}_{\vec k}$ with
\begin{equation}
    {\bm S}_k = \left(\begin{matrix}
        \alpha_k^* & 0 & 0& - \beta_k^* \\ 
        0 & \alpha_k & - \beta_k & 0 \\ 
        0 & - \beta_k^* & \alpha_k^* & 0 \\ 
        -\beta_k & 0 & 0 & \alpha_k
    \end{matrix}\right) 
\end{equation}
and $|\alpha_k|^2 - |\beta_k|^2 = 1$. The coefficients are obtained by solving the mode equations through the cycle~\cite{Agullo:2024lry}, and $|\beta_k|^2$ is the number of phonons created per mode. The state is thermal for the operators $\hat a_{\vec k}$, $\bra{\beta} \hat a_{\vec k} ^{\dagger} \hat a_{\vec k'}\ket{\beta}  = n_{\beta}(\omega_k) \, \delta^D(\vec k - \vec k')$, and squeezed for the operators $\hat b_{\vec k}$ that diagonalize the final Hamiltonian. Using the Bogoliubov transformation together with the mode expansion in Eq.~\eqref{eq:FieldExpansion}, we find for the smeared operators $\hat\Phi_I\equiv\hat\Phi_{f_I}$, $\hat\Pi_I\equiv\hat\Pi_{g_I}$
\begin{widetext}
\begin{align}\label{eq:squeezed_thermal_state}
    \langle\{\hat \Phi_I, \hat\Phi_J\}\rangle _{\beta,s} &= \int \frac{d^Dk}{(2\pi)^D}\frac{1}{\omega_k} \mathrm{Re}(\tilde{f}_I(\vec k)\tilde{f}_J^*(\vec k)) \left( (1+ 2|\beta_k|^2) - 2 \mathrm{Re}(\alpha_k\beta_ke^{2i\omega_k t_{\text{h}}}) \right) \left(1 + 2 n_{\beta} (\omega_k)\right), \\ 
        \langle{\{\hat \Pi_I, \hat\Pi_J\}}\rangle_{\beta,s} &= \int \frac{d^Dk}{(2\pi)^D}\omega_k \mathrm{Re}(\tilde{g}_I(\vec k)\tilde{g}_J^*(\vec k)) \left( (1+ 2|\beta_k|^2) + 2 \mathrm{Re}(\alpha_k\beta_ke^{2i\omega_k t_{\text{h}}}) \right) \left(1 + 2 n_{\beta} (\omega_k)\right), \\ 
        \langle \{\hat{\Phi}_I,\hat{\Pi}_J\}\rangle_{\beta,s} &= \int \frac{d^Dk}{(2\pi)^D} \mathrm{Re}(\tilde{f}_I(\vec{k})\tilde{g}_J^*(\vec k))\, 2\mathrm{Im} (\alpha_k\beta_ke^{2i\omega_k t_{\text{h}}}) (1+2n_{\beta}(\omega_k)), 
\end{align}
\end{widetext}

where $\tilde f_I$ and $\tilde g_I$ are the Fourier transforms of the smearing functions in Eqs.~\eqref{eq:f_ball}--\eqref{eq:f_shell}, $D$ is the spatial dimension, the phases of $\alpha_k$ and $\beta_k$ are referred to the end of the cycle, and $t_{\text{h}}$ is the hold time between the end of the cycle and the measurement; the results of Sec.~\ref{sec:results} are for the state at the end of the cycle, $t_{\text{h}}=0$. For $\beta_k=0$ these expressions reduce to those for a thermal covariance matrix in Eq.~\eqref{eq:ThermalCovariance}.

\textit{Effect of the cycle on the entanglement.}
Background dynamics in QFT is known to generate entanglement between some modes of the field that depend on the specific dynamics, and the cycle acts on the acoustic field, so the state that it leaves is not the thermal state from which it started. We therefore ask by how much the cycle modifies the entanglement that was already present, and in particular whether it can create entanglement that would be mistaken for that of the initial state.

Figure~\ref{fig:LN_2DBEC_contraction-expansion} compares the LN of the stationary thermal state with that of the state at the end of the cycle, computed from Eq.~\eqref{eq:squeezed_thermal_state}. The effect of the cycle is moderate, and its sign depends on the duration $\tau$ of each ramp of the cycle. For fast cycles, $\tau\lesssim0.2$~ms, the effect is small ($T_{\rm c}$ changes by less than $0.15$~nK). For $\tau\simeq0.3$--$0.8$~ms the cycle reduces the LN (for $N=6$ at $T=1$~nK from $0.65$ to $0.39$ at $\tau=0.5$~ms) and lowers $T_{\rm c}$ by up to $1.3$~nK. For $\tau\gtrsim0.9$~ms it increases the LN slightly and raises $T_{\rm c}$ by up to $0.5$~nK.

In Sec.~\ref{sec:results} we use $\tau=0.85$~ms, at the boundary between the two regions. The cycle is part of the measurement, so it must not create the entanglement that it is meant to reveal; at this $\tau$ the critical and detection temperatures coincide with those of the stationary state within $0.3$~nK for $N\geq3$, and for a single pair the cycle lowers $T_{\rm c}$ from $2.0$ to $1.2$~nK. With the full Bogoliubov dispersion the dependence on $\tau$ is the same, shifted to slightly shorter cycles: the cycle is neutral at $\tau\simeq0.75$~ms ($|\Delta T_{\rm c}|\leq0.1$~nK for $N\geq5$), and at $\tau=0.85$~ms it leaves the LN at $1$~nK unchanged and raises $T_{\rm c}$ by at most $0.40$~nK.

\end{document}